\documentclass[10pt,a4paper,twocolumn]{article}
\usepackage[a4paper,left=1.9cm,right=1.9cm,top=2.4cm,bottom=2.4cm,columnsep=0.7cm]{geometry}
\usepackage{amsmath}
\IfFileExists{newtxtext.sty}{\usepackage{newtxtext,newtxmath}}{\usepackage{times,amssymb}}
\usepackage[T1]{fontenc}
\usepackage{graphicx}
\usepackage{bm}
\usepackage{array}
\usepackage{tabularx}
\usepackage{booktabs}
\usepackage{url}
\usepackage{placeins}
\usepackage[authoryear,round]{natbib}
\usepackage[colorlinks=true,linkcolor=red,citecolor=blue,urlcolor=blue]{hyperref}
\usepackage{orcidlink}
\usepackage{caption}
\newcommand{\Cax}{C_{ax}}
\newcommand{\fbp}{f_{bp}}
\newcommand{\avg}[1]{\overline{#1}}

\title{Loss generation and energy budgets in the embedded rows of a multistage axial compressor}
\author{Gustavo Lopes\textsuperscript{1,*}\,\orcidlink{0000-0000-0000-0000}, Matteo Dellacasagrande\textsuperscript{1}\,\orcidlink{0000-0000-0000-0000}, Pawel J. Przytarski\textsuperscript{2}\,\orcidlink{0000-0000-0000-0000} and Davide Lengani\textsuperscript{1}\,\orcidlink{0000-0000-0000-0000}}
\date{\normalsize \textsuperscript{1}DIME, University of Genova, Via Montallegro 1, 16145 Genova, Italy\\
\textsuperscript{2}School of Aerospace, Mechanical and Mechatronic Engineering, The University of Sydney, Sydney, NSW 2006, Australia\\[4pt]
\small \textsuperscript{*}Corresponding author: \href{mailto:gustavo.filipe.docarmolopes@edu.unige.it}{gustavo.filipe.docarmolopes@edu.unige.it}}

\begin{document}
\twocolumn[
\begin{@twocolumnfalse}
\maketitle
\vspace{-6pt}
\noindent\rule{\linewidth}{0.4pt}\par\vspace{4pt}
\noindent\textbf{Abstract}\par\vspace{2pt}
\noindent The loss of an embedded compressor row is generated partly on the blade and partly by the mixing of the wakes and the turbulence that the row receives from upstream. Design methods treat the two parts separately, with a mixing plane for the inflow and a transition correlation for the blade, because resolved data for a row with neighbours on both sides have not been available. This paper evaluates the entropy and turbulent kinetic energy budgets of every row of a wall-resolved simulation of an eleven-row axial compressor at a chord Reynolds number of $2.5\times10^{5}$, region by region and frequency by frequency. The boundary layers and the wake generate three-quarters of the loss of an embedded row. This part is the same in every row from the first stator and does not depend on the thickness of the suction side boundary layer, which grows along the stages as transition moves forward under the more turbulent inflow. The passage generates the remaining quarter by mixing the chopped wakes. This is the part that grows from the first to the fifth stage. The chopped wake enters the passage as fluctuation energy of the row frame while the potential field of the downstream row does work on it. Of the two together, one part returns to the mean flow through a negative production while the rest is dissipated. A row simulated without a downstream neighbour has no such pressure work. A Fourier decomposition over an integer number of blade passing periods separates the blade passing content, the trailing edge shedding family and the broadband turbulence in every term of the budget. It shows that the blade passing content hands its energy to the turbulence through hundreds of weak triadic interactions, with the amount transferred in the passage set from the first chopped wake. These budgets give the terms that a mixing plane, a deterministic stress model, and an inflow turbulence specification have to represent for an embedded row.
\par\vspace{4pt}
\noindent\textbf{Keywords:} multistage compressor, loss generation, entropy budget, turbulent kinetic energy budget, interscale energy transfer
\par\vspace{4pt}\noindent\rule{\linewidth}{0.4pt}
\vspace{10pt}
\end{@twocolumnfalse}
]

% ---- body of the manuscript from \section{Introduction} to the last section, pasted
% unchanged from the cas-dc (or cas-sc) file. Keep figure*/table* for full-width floats,
% \columnwidth and \textwidth in \includegraphics, \citep/\citet, \eqref.
% Two-column rule: a figure* or table* read while page N is being built appears on
% page N+1 at the earliest. Put its source at the start of the section, or right after
% the first citation, with [!t], so it is read before the page break.
\section{Introduction}\label{sec:intro}
A multistage axial compressor is designed stage by stage. Once the end wall boundary layers have reached their equilibrium thickness, every stage is assumed to receive the same inflow as its neighbours and to return the same loss and deviation, which is the repeating stage condition of \citet{smith1970}. The performance of one stage is then stacked through a throughflow or mixing plane calculation, and each step of that calculation stands in for one term of the energy budget of an embedded row, that is, of a row with neighbours upstream and downstream. The mixing plane mixes the upstream wakes out at the interface and charges the whole mixing loss to it, although part of the wake deficit is recovered reversibly in the next passage \citep{smith1966}. The phase-locked unsteadiness that crosses the interface is either dropped or carried by a deterministic stress that needs a transport model of its own \citep{adamczyk1986,vandewall2000}. The inflow turbulence is reduced to an intensity and a length scale \citep{camp1995}, and the transition of the blade boundary layers to a correlation on them \citep{mayle1991}. A modeller therefore needs to know which of these terms matter in an embedded row, how large each of them is and from which row it settles, and these are questions that cannot be answered without data for an embedded row. The present paper provides such data from one simulation.

Scale-resolving simulations of compressor blades have so far been confined to one row, fed by a clean inflow or by the wakes of moving bars \citep{zaki2010,przytarski2021}, or to one stage at a coarser resolution \citep{gourdain2015}. A single row receives an inflow that no embedded row sees. In a single stage, the wakes arrive unmixed while the row downstream of the pair, whose potential field reaches into the passage \citep{przytarski2020}, is absent. The repeating stage simulations of \citet{przytarski2021} and \citet{przytarski2025} recycle the velocity field of the outlet of one passage to its inlet with the change of frame, which imposes the repeating stage condition rather than testing it. Because only the vortical content is recycled, the potential field of a neighbouring row, upstream or downstream, is absent there as well. \citet{przytarski2026gt2} went one step further and simulated the rows themselves, a quasi-three-dimensional compressor of eleven rows built from one controlled diffusion airfoil (\emph{CDA}), of which they described the flow field, the incidence drift and the loss buckets. The present paper evaluates the entropy and energy budgets of that simulation row by row.

The inflow of an embedded row is a train of wakes that have been generated, strained, chopped, and partly dissipated in several passages upstream, together with the turbulence that travels with them. On the blade, the wakes trigger transition in periodic strips while the calmed regions behind them delay it between one wake and the next \citep{halstead1997a,mailach2002}. The disturbances enter the boundary layer as streaks whose breakdown bypasses the Tollmien-Schlichting route \citep{wu1999,zaki2013}. The pressure gradient of each side of the blade selects which of them are amplified \citep{zaki2010}. In the passage, the chopped wakes are strained and mixed by the mean flow of the row. The loss measure that survives both the change of frame between rotors and stators and the mixing of such an inflow is the entropy \citep{denton1993}, whose budget closes from a scale-resolving simulation as the dissipation of the mean strain plus the dissipation of the turbulence \citep{wheeler2016}. A stagnation pressure coefficient, by contrast, depends on how the unsteady inflow is averaged \citep{cumpsty2006} and on whether the turbulent transport of the fluctuations is counted, which changes the loss of a cascade under unsteady inflow by up to 40\% \citep{przytarski2024}. Every entropy budget of this kind has been formed for a row without a neighbour downstream.

The deterministic and the turbulent content of the inflow are separated here by a Fourier decomposition in time over an integer number of blade passing periods, which assigns every term of the kinetic energy budget to a frequency. In such a budget, the convective nonlinearity becomes a sum over triads, that is, over sets of three frequencies that add to zero, within which one mode donates energy to another through a third one that enables the exchange without gaining from it \citep{waleffe1992}. The resulting spectral energy budget has been formed for the coherent kinetic energy of bluff body wakes \citep{baj2017,biswas2022} and of jets \citep{nekkanti2025}, with \citet{yeung2026} giving its most recent form. Applied to a blade row under periodic inflow, it gives the exchange between the blade passing content and the turbulence, which is precisely the term that a transport model of the deterministic stress requires \citep{vandewall2000}.

Three questions are answered. The first is where the loss of an embedded row is generated, whether in the boundary layers and the wake of the blade or in the mixing of the upstream wakes inside the passage, and by which mechanism. The second is how the energy budget of each region is balanced, which of its terms a row simulated alone or with one neighbour misses, and from which row each term settles. The third is how much energy the blade passing content transfers to the turbulence, whether through a few interactions or through a continuum of them. The answers are integrated budgets per region and per frequency family, each with the row from which it is settled. The manuscript is organised as follows. Section~\ref{sec:setup} describes the simulation, and section~\ref{sec:framework} the three budgets. Section~\ref{sec:results} presents the results in the physical plane first, with the loss sources and the budget of the turbulent kinetic energy, then in the frequency domain, with the spectral content, its budget and the exchanges between its families.

%% ------------------------------------------------------------------
\section{Test case and numerical setup}\label{sec:setup}
\begin{figure*}
  \centering
  \includegraphics[width=\textwidth]{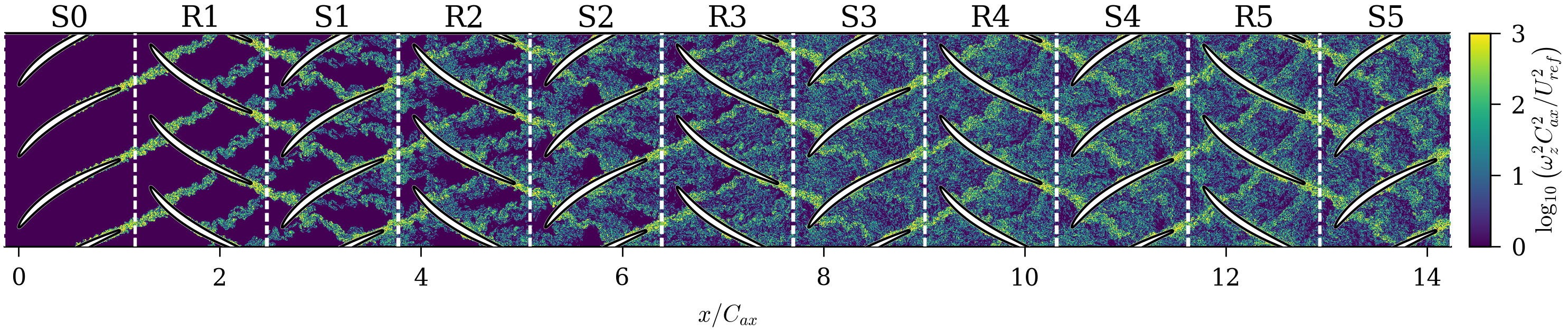}
  \caption{Instantaneous enstrophy of the spanwise vorticity at midspan, shown on a logarithmic scale over three pitches of the eleven rows. The dashed lines mark the inlet and outlet stations of every row.}
  \label{fig:enstrophy}
\end{figure*}

The compressor is the quasi-three-dimensional eleven-row configuration of \citet{przytarski2026gt2}. An inlet stator, S0, is followed by five stages whose rotors and stators are numbered R1 and S1 to R5 and S5, and all eleven rows are built from the same controlled diffusion airfoil (\emph{CDA}) \citep{przytarski2021}. The blade count ratio is 1:1, and the degree of reaction is 50\%, so that rotors and stators share the geometry in their own frames. Table~\ref{tab:case} collects the operating point and the geometry. The flow is compressible, and the density rises through the stages, so that the relative inlet Reynolds number, the Mach number, and the incidence drift from stage to stage. \citet{przytarski2026gt2} quantify this drift and show that every row operates within $2^\circ$ of its design incidence. Figure~\ref{fig:enstrophy} shows the instantaneous spanwise enstrophy $\omega_z^2$ at midspan and gives the picture that the rest of the paper quantifies. The wake of every row is chopped by the next row, convected through its passage, and sheared into its boundary layers. The suction sides carry the periodic turbulent strips of wake-induced transition, the pressure side boundary layers stay thin, and the small-scale content builds up through the first stages. The figure also fixes the axial coordinate $x/\Cax$ and the inlet and outlet stations of the rows, which are placed at the sliding interfaces between the blocks. These stations bound every row quantity below, and in an embedded row they sit at the same distance from the leading and from the trailing edge.

\begin{table}
  \caption{Operating point and geometry. $U$ is the blade speed, $V_x$ the axial velocity, $V_{in}$ the row inlet velocity in the row frame, $\Delta h_0$ the stage stagnation enthalpy rise, $\fbp$ the blade passing frequency, $C$ the chord, $\Cax$ the axial chord and $d_{TE}$ the trailing edge diameter.}
  \label{tab:case}
  \centering
  \footnotesize
  \setlength{\tabcolsep}{3pt}
  \begin{tabular*}{\columnwidth}{@{\extracolsep{\fill}}lr@{}}
    \hline
    $Re = V_{in}\Cax/\nu$ & $2.5\times10^{5}$ \\
    $Ma_{in}$ & 0.20 \\
    $\Phi = V_x/U$ & 0.563 \\
    $\Psi = \Delta h_0/U^2$ & 0.44 \\
    $F_{red} = \fbp\Cax/V_{in}$ & 2.54 \\
    $C/\Cax$ & 1.20 \\
    $d_{TE}/\Cax$ & 0.023 \\
    pitch$/\Cax$ & 0.707 \\
    axial gap$/\Cax$ & 0.3 \\
    span$/\Cax$ & 0.187 \\
    \hline
  \end{tabular*}
\end{table}

\begin{figure}
  \centering
  \includegraphics[width=\columnwidth]{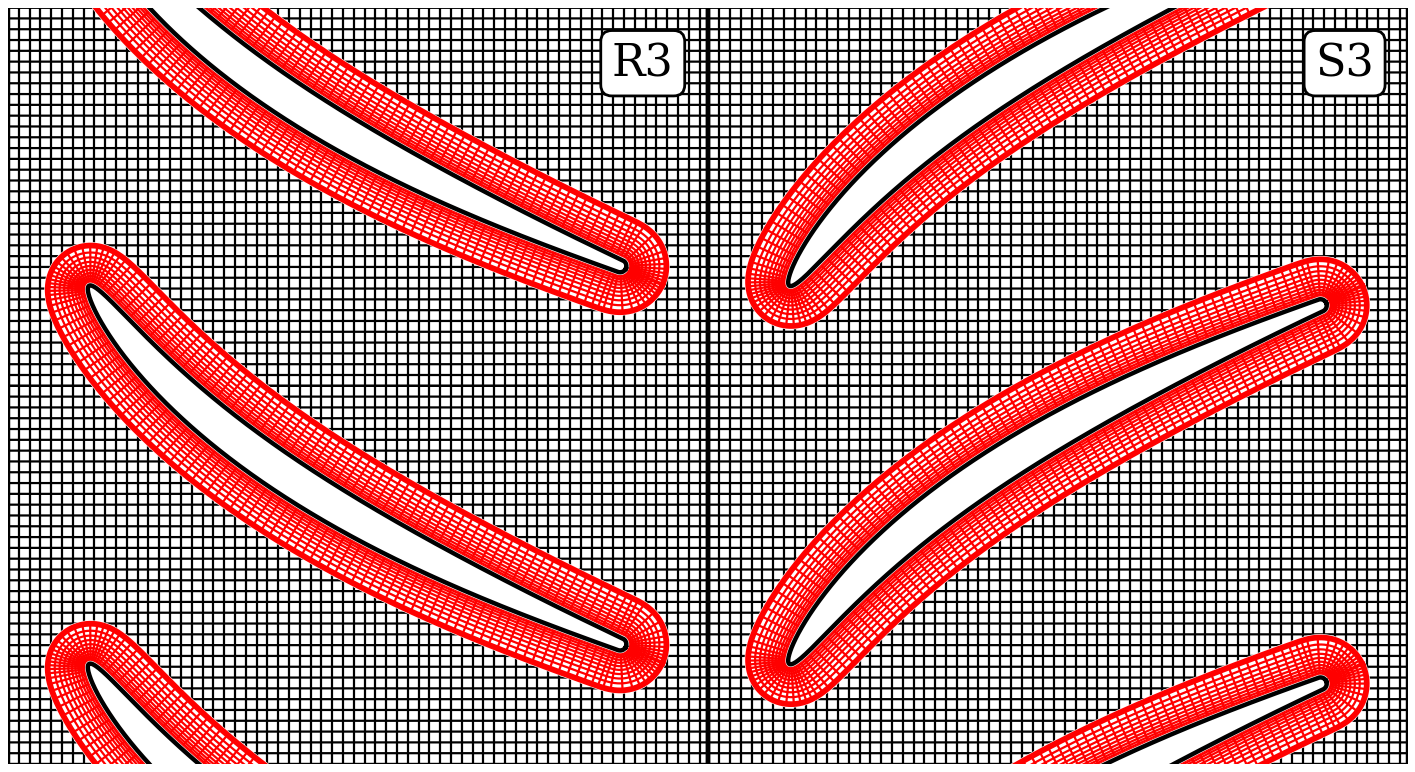}
  \caption{Overset mesh of stage 3 over two pitches, drawn with every eighth grid line. The Cartesian background blocks are black, the O-grids red, and the blades white. The vertical line is the sliding interface.}
  \label{fig:layout}
\end{figure}

The compressible Navier-Stokes equations are integrated with the high-order solver HiPSTAR \citep{sandberg2019}, which is fourth-order accurate in space and time. Each row is meshed with an O-grid around the blade overlaid on a Cartesian background block (figure~\ref{fig:layout}), which makes 22 blocks in all. The background blocks of consecutive rows meet at ten sliding interfaces, one between every rotor and stator. The same blocks are repeated for every row with a periodic span. The mesh holds $3.6\times10^{9}$ points. In the turbulent part of the boundary layers of every blade, measured in viscous units of the local friction velocity, the largest spacings are $\Delta n^+ = 1.3$ at the wall, $\Delta s^+ = 10$ along the wall, and $\Delta z^+ = 7$ in the span. Stagnation pressure and temperature are imposed at the inlet together with a low level of vortical disturbances. The outlet static pressure sets the operating point. The simulation ran on the LEONARDO system of CINECA. Two records were taken once the transient had left the domain. The time-averaged statistics used in \S\ref{sec:framework} were accumulated over 27 blade-passing periods. The three-dimensional snapshots used for the spectral analysis were stored over 30 blade passing periods at 20 per period, which gives 600 snapshots and 40~TB.

%% ------------------------------------------------------------------
\section{Mathematical framework}\label{sec:framework}
Three budgets are used, and each answers one of the questions of the introduction. The entropy budget gives the loss of a region as the sum of two sources, the dissipation of the mean strain and the dissipation of the turbulence, and so locates the loss. The budget of the turbulent kinetic energy expresses the second source through production and transport, and so says where the energy that a region dissipates was produced and how it reached the region. The same budget transformed to the frequency domain assigns each term to the blade passing content, to the shedding content, or to the turbulence, and resolves its nonlinear term into the exchanges between them. This section defines the three budgets in turn and then the regions over which they are integrated.

\subsection{Averaging and loss coefficient}
Positions are $\bm{x} = (x, y, z)$ and velocities $\bm{u} = (u, v, w)$, with $x$ axial, $y$ pitchwise and $z$ spanwise. Every quantity $q$ is split into a time average $\avg{q}$ and a fluctuation $q'$, with $U_i = \avg{u_i}$ the mean velocity. Velocities are those of the row frame, which is the relative frame for the rotors and the absolute one for the stators. At $Ma = 0.20$ the density fluctuations enter the averaged equations at order $Ma^2$ and are neglected. The density then appears only through its mean $\rho$, so the budgets below take their constant density form with $\rho$ as a local coefficient. Pitchwise averages at a station are mass flux weighted, $q_f = \int \rho u\,q\,\mathrm{d}y / \int \rho u\,\mathrm{d}y$, except for $p$ and $T$, which are area weighted. The loss of a row is measured by its entropy generation over the inlet dynamic head $h_{0,in} - h_{in} = \tfrac12 V_{in}^2$,
\begin{equation}
\zeta_s = \frac{T_{out}}{\dot m_{in}\,(h_{0,in} - h_{in})} \int_\Omega \sigma\,\mathrm{d}\Omega ,
\label{eq:loss}
\end{equation}
where $\sigma$ is the entropy generation rate per unit volume defined in the next subsection, $\dot m_{in}$ is the mass flow through the inlet station, and the outlet temperature $T_{out}$ converts the entropy generated into lost work per unit mass \citep{denton1993}. For a stationary record, (\ref{eq:loss}) equals the rise of the flux-averaged entropy between the stations, $T_{out}(s_{out} - s_{in})$ with $s = c_p \ln T - R \ln p$. The volume form is used throughout because it assigns the loss to the region and to the mechanism that generate it.

\subsection{Entropy budget}
The entropy transport equation, Reynolds decomposed and time averaged in the form of \citet{przytarski2024}, defines the entropy generation rate $\sigma$ of (\ref{eq:loss}) as the time average of the substantial derivative of the entropy,
\begin{equation}
\sigma \equiv \rho\,\avg{\frac{Ds}{Dt}} = \mathcal{S}_m + \mathcal{S}_t + \mathcal{S}_q + \mathcal{S}_r ,
\label{eq:entropy}
\end{equation}
with
\begin{equation}
\begin{split}
\mathcal{S}_m &= \frac{\mu}{\avg{T}}\left(2 S_{ij} S_{ij} - \tfrac23 \frac{\partial U_k}{\partial x_k}\frac{\partial U_k}{\partial x_k}\right), \qquad
\mathcal{S}_t = \frac{\rho\,\varepsilon}{\avg{T}} , \\
\mathcal{S}_q &= \frac{\kappa}{\avg{T}^2}\frac{\partial \avg{T}}{\partial x_k}\frac{\partial \avg{T}}{\partial x_k}, \qquad
\mathcal{S}_r = \frac{\partial}{\partial x_k}\left(\frac{\kappa}{\avg{T}}\frac{\partial \avg{T}}{\partial x_k}\right) .
\end{split}
\label{eq:entropyterms}
\end{equation}
The averaged substantial derivative expands as $\rho\,\partial\avg{s}/\partial t + \rho\,U_j\,\partial\avg{s}/\partial x_j + \rho\,\partial\avg{u_j' s'}/\partial x_j$, the rate of change and the advection of the mean entropy by the mean flow, plus the turbulent transport of entropy, a divergence that integrates to a flux through the boundary of a region and generates nothing. The generation itself has four parts, where $\mathcal{S}_m$ is the dissipation of the mean strain $S_{ij} = \tfrac12(\partial_j U_i + \partial_i U_j)$, $\mathcal{S}_t$ the turbulent dissipation, with $\varepsilon$ the dissipation rate of the turbulent kinetic energy defined in the next subsection, $\mathcal{S}_q$ the irreversible generation by heat conduction down the mean temperature gradient, and $\mathcal{S}_r$ the reversible entropy change by the heat fluxes, with $\kappa$ the thermal conductivity. $\mathcal{S}_q$ is three orders of magnitude below the dissipation at this Mach number, while $\mathcal{S}_r$ integrates to the heat flux through the boundary of a region, which is zero at the adiabatic walls. Both are omitted below, so the loss of a region is (\ref{eq:loss}) with $\sigma = \mathcal{S}_m + \mathcal{S}_t$ integrated over that region.

\subsection{Turbulent kinetic energy budget}
The turbulent dissipation is evaluated from the other terms of the budget of the turbulent kinetic energy, in the form that \citet{lopes2026jt} applied to a cascade. With $k = \tfrac12 \avg{u_i' u_i'}$ and $s_{ij}' = \tfrac12(\partial_j u_i' + \partial_i u_j')$, the turbulent kinetic energy obeys
\begin{equation}
\rho\,\frac{\partial k}{\partial t} + \mathcal{C} = \mathcal{P} + \mathcal{D}_T + \mathcal{D}_p + \mathcal{D}_v + \Pi - \rho\,\varepsilon ,
\label{eq:tke}
\end{equation}
with
\begin{equation}
\begin{split}
\mathcal{C} &= \rho\,U_j \frac{\partial k}{\partial x_j}, \qquad
\mathcal{P} = -\rho\,\avg{u_i' u_j'}\frac{\partial U_i}{\partial x_j}, \\
\mathcal{D}_T &= -\tfrac12\rho\,\frac{\partial \avg{u_i' u_i' u_j'}}{\partial x_j}, \qquad
\mathcal{D}_p = -\frac{\partial \avg{p' u_j'}}{\partial x_j}, \\
\mathcal{D}_v &= \frac{\partial}{\partial x_j}\left(2\mu\,\avg{u_i' s_{ij}'}\right), \qquad
\Pi = \avg{p'\,\frac{\partial u_j'}{\partial x_j}}, \qquad
\rho\,\varepsilon = 2\mu\,\avg{s_{ij}' s_{ij}'} .
\end{split}
\label{eq:tketerms}
\end{equation}
Here $\mathcal{C}$ is the advection of turbulent kinetic energy by the mean flow, $\mathcal{P}$ the production by the mean strain, $\mathcal{D}_T$ the turbulent transport, $\mathcal{D}_p$ the pressure transport, $\mathcal{D}_v$ the viscous diffusion, $\Pi$ the pressure dilatation, and $\varepsilon$ the dissipation rate per unit mass. The velocity statistics are stationary, so the rate of change vanishes. $\Pi$ is dropped because its integral is two orders of magnitude below the production in every row. Solving (\ref{eq:tke}) for the dissipation under these two conditions gives
\begin{equation}
\rho\,\varepsilon = \mathcal{P} + \mathcal{D}_T + \mathcal{D}_p + \mathcal{D}_v - \mathcal{C},
\label{eq:epsclosure}
\end{equation}
and inserting this into $\mathcal{S}_t$ of (\ref{eq:entropyterms}) expresses the turbulent part of the entropy generation as the production of turbulent kinetic energy plus its net transport into the point \citep{przytarski2024,lopes2026jt}. Every value of the turbulent dissipation reported below is this combination. Every figure uses the sign convention of (\ref{eq:tke}), in which a term is positive where it adds turbulent kinetic energy at a point. The three transport terms are divergences, so over a region they integrate to fluxes through its boundary and generate nothing. They move energy between regions and through the stations.

\subsection{Regions}
\begin{figure}
  \centering
  \includegraphics[width=\columnwidth]{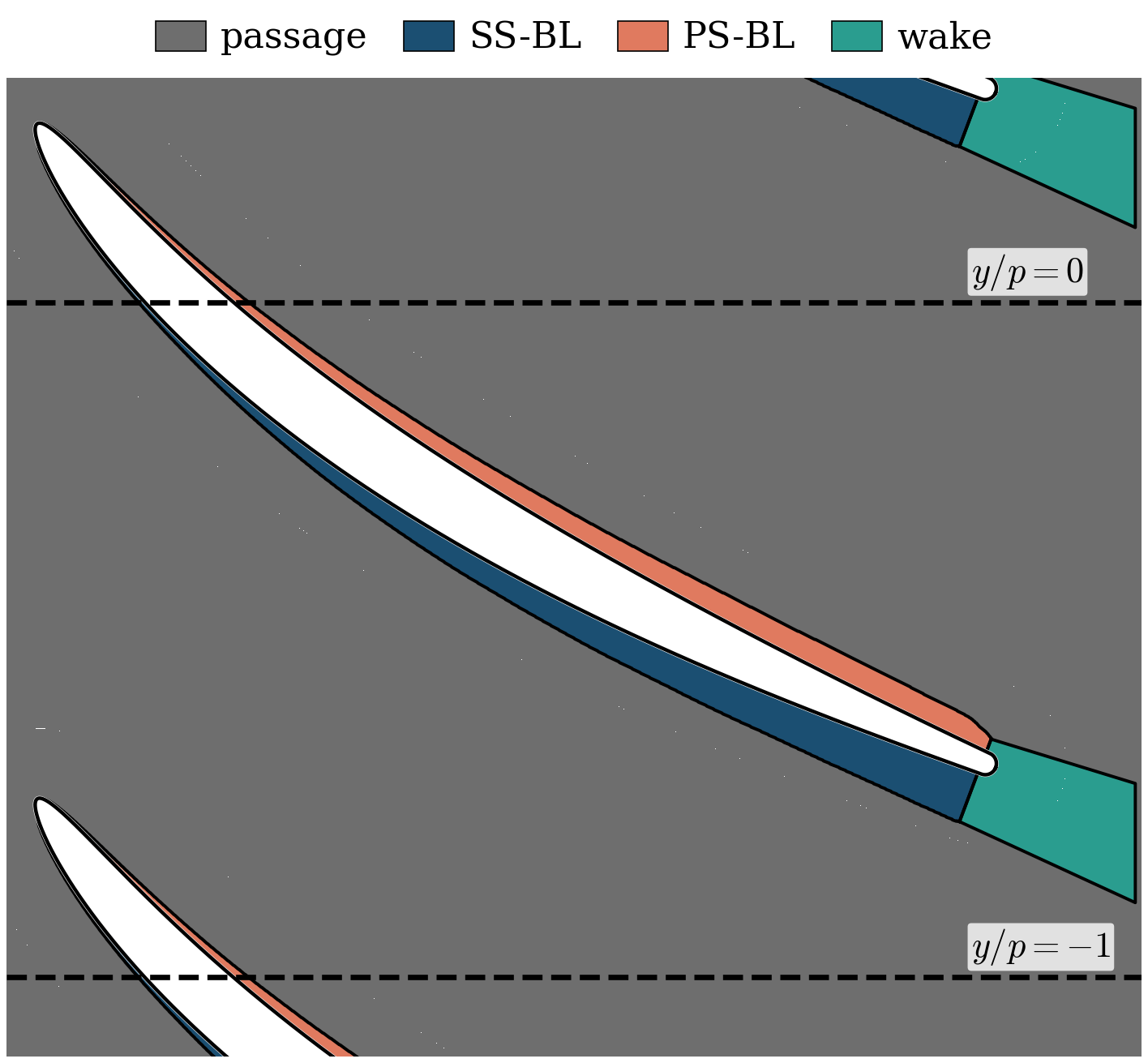}
  \caption{Integration regions of rotor R3, namely the suction side boundary layer, the pressure side boundary layer, the wake and the passage. The blade is white.}
  \label{fig:regions}
\end{figure}

Four regions of every row are integrated separately. Figure~\ref{fig:regions} shows them for R3. The suction and pressure side boundary layers extend from the wall to $1.05\,\delta_e$ along the wall normal, where $\delta_e$ is the edge given by the generalised velocity method of \citet{coleman2018}. The generalised velocity
\begin{equation}
\tilde u(n) = -\int_0^{n} \avg{\omega}_z\,\mathrm{d}n' ,
\label{eq:coleman}
\end{equation}
built from the mean spanwise vorticity $\avg{\omega}_z$ along the wall-normal coordinate $n$, reaches a plateau $\tilde u_\infty$ outside the vortical layer. $\delta_e$ is the height where $\tilde u = 0.99\,\tilde u_\infty$. The plateau is taken at the outermost point where $|\avg{\omega}_z|$ exceeds 1\% of its profile maximum, which excludes the rotational free stream of the chopped upstream wakes. The two boundary layers end at the trailing edge circle. The wake starts from their outer edges and ends at the outlet station, bounded by lines parallel to the outlet metal angle that are widened where the enstrophy profile normal to that line is wider. The remainder of the row is the passage. Every cell of the overset mesh is counted once.

\subsection{Spectral form of the budget}
The fluctuation of the record of $N = 600$ snapshots is decomposed by a discrete Fourier transform in time at every point,
\begin{equation}
\hat u_i(\bm{x}; n) = \frac{1}{N} \sum_{q=0}^{N-1} u_i'(\bm{x}, t_q)\, e^{-\mathrm{i}\,2\pi n q/N},
\label{eq:dft}
\end{equation}
where $t_q$ are the sampling instants and $n$ is the integer frequency bin. The hat denotes a transformed quantity, an asterisk the complex conjugate, and $\Re$ the real part. With this normalisation, the sum over the bins of $|\hat u_i|^2$ is the time average of $u_i'^2$, so that the spectral quantities below sum to their time-averaged counterparts. The record spans 30 blade passing periods, so bin $n$ oscillates $n/30$ times per period and $f/\fbp = n/30$. The blade passing frequency falls exactly in bin 30 and its harmonics in bins 60, 90, and so on, so the periodic content does not leak. Fourier modes are referred to by their frequency $f/\fbp$ throughout. Transforming the fluctuation momentum equation and projecting it on the mode yields the transport equation of the spectral energy $\hat E = \tfrac12 \rho\,\hat u_i \hat u_i^{*}$,
\begin{equation}
\hat{\mathcal{C}} = \hat{\mathcal{P}} + \hat{\mathcal{N}} + \hat{\mathcal{D}}_p + \hat{\mathcal{D}}_v - \rho\,\hat\varepsilon ,
\label{eq:modebudget}
\end{equation}
with
\begin{equation}
\begin{split}
\hat{\mathcal{C}} &= \rho\,U_j \frac{\partial \hat E}{\partial x_j}, \qquad
\hat{\mathcal{P}} = -\rho\,\Re\!\left[\hat u_i \hat u_j^{*}\right]\frac{\partial U_i}{\partial x_j}, \\
\hat{\mathcal{N}} &= -\rho\,\Re\!\left[\hat u_i^{*}\,\widehat{u_j' \partial_j u_i'}\right], \qquad
\hat{\mathcal{D}}_p = -\frac{\partial}{\partial x_j}\Re\!\left[\hat p\,\hat u_j^{*}\right], \\
\hat{\mathcal{D}}_v &= \frac{\partial}{\partial x_j}\left(2\mu\,\Re\!\left[\hat u_i^{*}\hat s_{ij}\right]\right), \qquad
\rho\,\hat\varepsilon = 2\mu\,\hat s_{ij}\hat s_{ij}^{*} ,
\end{split}
\label{eq:modeterms}
\end{equation}
where $\hat s_{ij} = \tfrac12(\partial_j \hat u_i + \partial_i \hat u_j)$ and every transformed quantity is evaluated at bin $n$. The terms are the spectral counterparts of (\ref{eq:tketerms}) for the energy of one mode, with the rate of change and the pressure dilatation dropped as in (\ref{eq:epsclosure}). They are averaged in the span, so that every spectral quantity is a field in the $(x, y)$ plane. The sum of (\ref{eq:modebudget}) over the modes recovers (\ref{eq:tke}). The cubic nonlinearity enters as the single term $\hat{\mathcal{N}}$. Summed over the modes, it is the turbulent transport $\mathcal{D}_T$, a flux through the boundary of a region, but mode by mode it contains in addition the exchange of energy between frequencies, which the transform turns into a discrete convolution. Expanding the convolution writes the nonlinear term of a recipient mode $n$ as a sum over donor modes $l$ and catalyst modes $m$ with $n = (l + m) \bmod N$, which is the one-sided form of the resonance condition $f_l \pm f_m \pm f_n = 0$ \citep{waleffe1992}. The energy that the pair $(l, m)$ transfers to the mode $n$ over a region $\Omega$ is
\begin{equation}
\mathcal{T}[l,m] = -\int_\Omega \rho\,\Re\!\left[\hat u_i^{\,n*}\,\hat u_j^{\,m}\,\frac{\partial \hat u_i^{\,l}}{\partial x_j}\right]\mathrm{d}\Omega ,
\label{eq:triad}
\end{equation}
which is positive when the recipient gains and in which the catalyst is the advecting mode. The sum over the donors reconstructs the nonlinear term of each recipient, $\int_\Omega \hat{\mathcal{N}}(n)\,\mathrm{d}\Omega = \sum_l \mathcal{T}[l,n-l]$. The partner of $\mathcal{T}[l,m]$ is $\mathcal{T}[n,-m]$, the energy that $l$ receives from $n$ through the same catalyst. Their sum is a boundary flux of the transport, while their difference is the energy exchanged between $l$ and $n$, which is conserved over the triad \citep{waleffe1992,cheung2014}. Only this antisymmetric part,
\begin{equation}
\mathcal{A}[l,m] = \tfrac12\left(\mathcal{T}[l,m] - \mathcal{T}[n,-m]\right), \qquad n = l + m,
\label{eq:anti}
\end{equation}
is used in what follows. \S\ref{sec:res:triad} explains how it is read. The tensor (\ref{eq:triad}) was evaluated with the GPU framework of \citet{lopes2026gpu}, which is openly available.

%% ------------------------------------------------------------------
\section{Results and discussion}\label{sec:results}

\subsection{Mean flow and boundary layers}\label{sec:res:mean}
\begin{figure}
  \centering
  \includegraphics[width=\columnwidth]{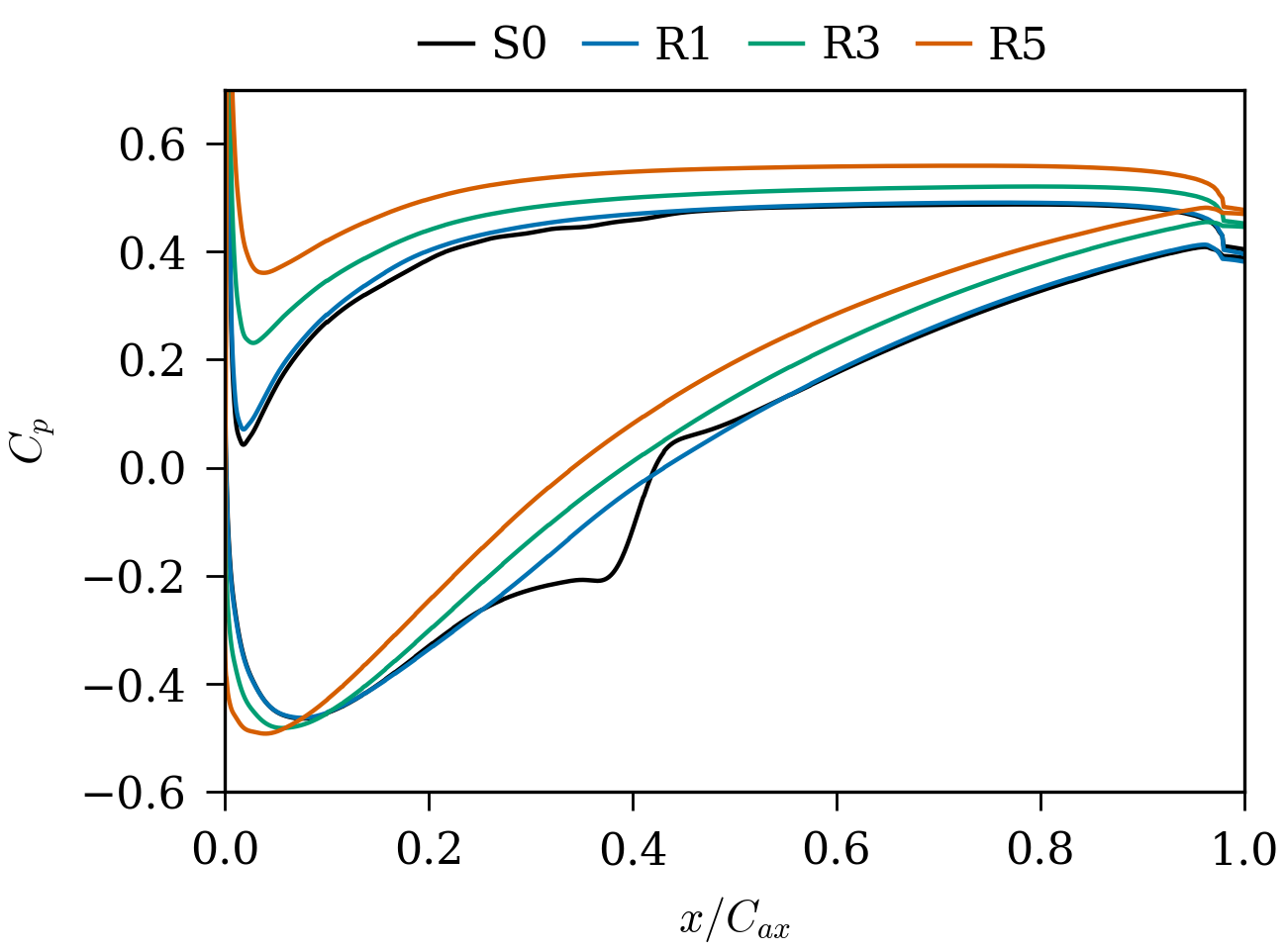}
  \caption{Pressure coefficient $C_p$ of both surfaces of S0, R1, R3 and R5 against $x/\Cax$, in the inlet reference of each row and averaged over a moving window of $0.02\,\Cax$ beyond the leading edge.}
  \label{fig:loading}
\end{figure}

The discussion of the mean flow and of the spectra considers four rows, chosen for the inflow that each of them receives. S0 receives a clean inflow, R1 the first chopped wake, R3 a wake that has been through two stages of mixing, and R5 the most mixed inflow of the rotors. The seven rows that are not drawn fall in sequence between them. Figure~\ref{fig:loading} gives their pressure coefficient $C_p = (p - p_{in})/(\tfrac12\rho_{in}V_{in}^2)$. The three embedded rows show one shape of distribution, shifted upward from R1 to R5 by the rise of the static pressure through the stages relative to the inlet dynamic head of the row, which \citet{przytarski2026gt2} quantify. On the suction side, the minimum sits within the first 8\% of the axial chord, slightly earlier in the aft rows, and is followed by a monotonic diffusion to the trailing edge, while the pressure side is flat over most of the axial chord. The inlet stator departs from this shape with a plateau over the front quarter of its suction side, the signature of a laminar separation bubble under the clean inflow of the first row. No embedded row shows such a plateau, so the suction side boundary layer of every embedded row, fed by the wakes of the row upstream, is attached.

\begin{figure}
  \centering
  \includegraphics[width=\columnwidth]{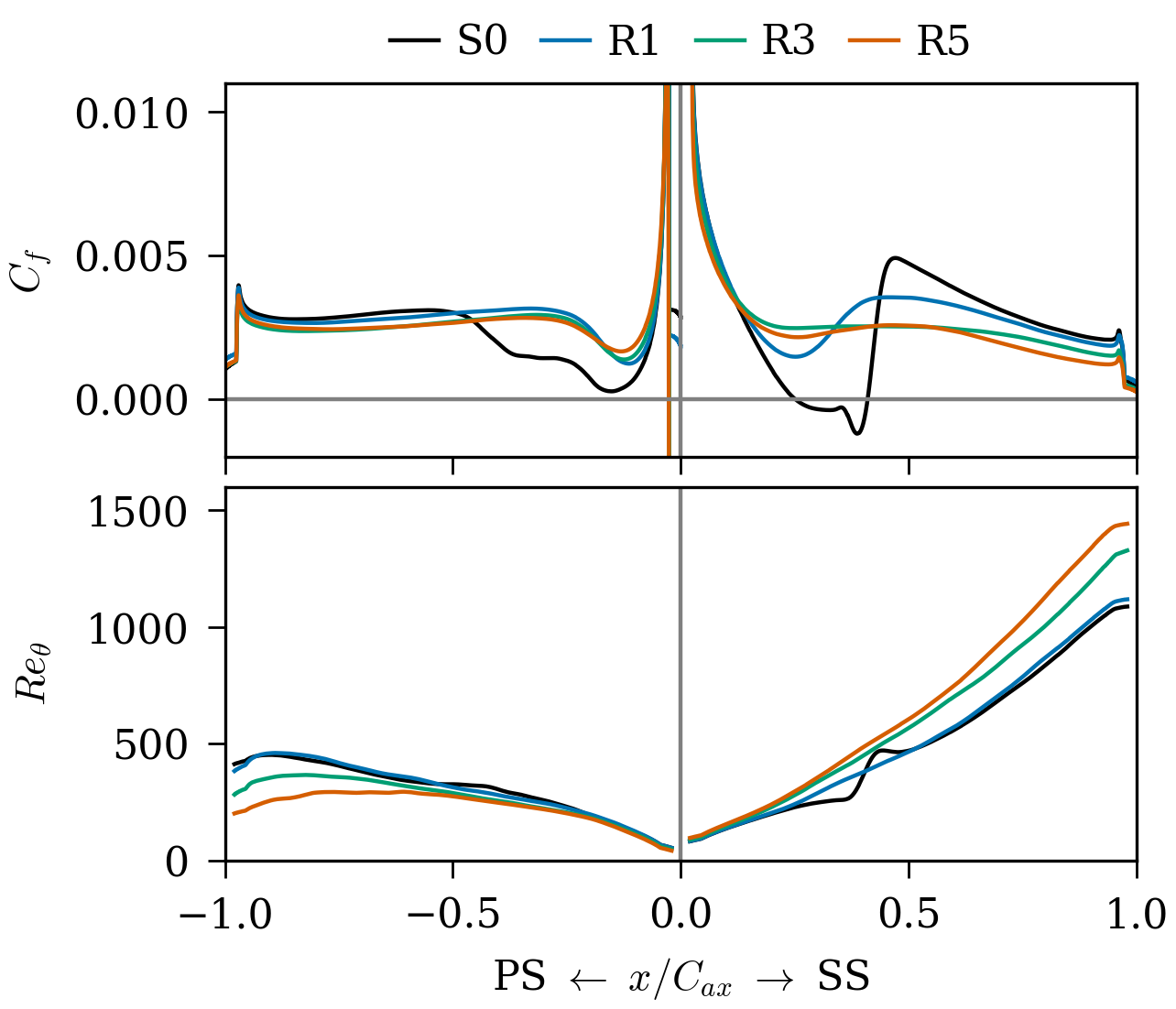}
  \caption{Skin friction coefficient and momentum thickness Reynolds number along the blades of S0, R1, R3 and R5, with the pressure side at negative and the suction side at positive $x/\Cax$. $C_f$ is averaged over a moving window of $0.02\,\Cax$. The grey line marks $C_f = 0$.}
  \label{fig:blstate}
\end{figure}

The boundary layers of the same four rows are described by the skin friction coefficient $C_f = \tau_w/(\tfrac12\rho_{in}V_{in}^2)$ and by the momentum thickness Reynolds number $Re_\theta = V_e\theta/\nu$, where $V_e$ is the velocity at the boundary layer edge defined in \S\ref{sec:framework} (figure~\ref{fig:blstate}). On the suction side of the three embedded rows, $C_f$ decays from the leading edge to a minimum near a quarter of the axial chord and rises again through transition, which the periodic strips of figure~\ref{fig:enstrophy} show to be wake-induced. On the pressure side, it rises within the first tenth of the axial chord, so the pressure side boundary layer transitions early. The inlet stator differs on both sides. Its suction side $C_f$ falls below zero and recovers at 40\% of the axial chord, the separation bubble of figure~\ref{fig:loading}, while its pressure side $C_f$ stays close to zero over the front half of the blade without crossing it. From R1 to R5, the suction side minimum of $C_f$ rises, which shows that the boundary layer of the aft rows no longer recovers a laminar state between two wakes, and $Re_\theta$ at the trailing edge grows accordingly, by about 30\% from R1 to S5 over all rows, with the last two stages close to each other. On the pressure side, $Re_\theta$ at the trailing edge decreases weakly. The suction side boundary layer thus carries a row dependence, which the loss may or may not inherit.

\subsection{Loss sources}\label{sec:res:loss}
\begin{figure*}
  \centering
  \includegraphics[width=\textwidth]{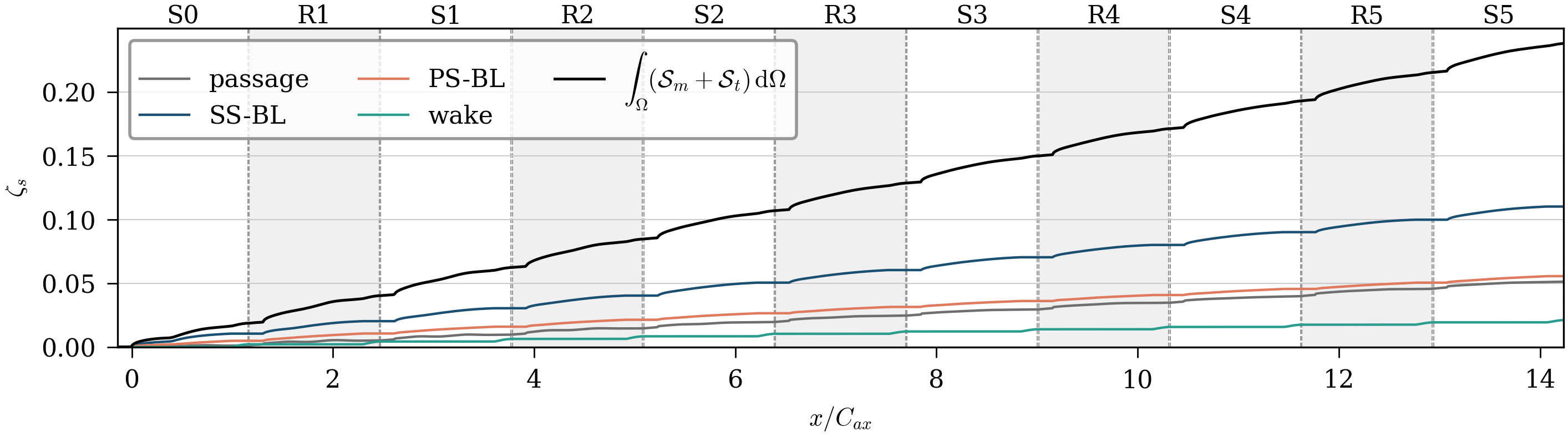}
  \caption{Cumulative entropy generation per region and in total along the stages, obtained by accumulating (\ref{eq:loss}) in $x$ with each row scaled by its own inlet reference. The rotor rows are shaded, and the dashed lines mark the inlet and outlet stations of every row.}
  \label{fig:lossaxial}
\end{figure*}

The entropy generation of an embedded row (\ref{eq:loss}) amounts to 0.021 to 0.023 of its inlet dynamic head, and to 0.019 in the inlet stator. Figure~\ref{fig:lossaxial} accumulates it per region along the machine, with each row scaled by its own inlet reference. Within a row, the curves of the two boundary layers rise in a step at the leading edge and then at a constant rate, the pressure side at half the rate of the suction side. The wake curve rises only between the trailing edge and the outlet station, where the wake mixes, whereas the passage curve rises at a uniform rate from the inlet to the outlet station. From one row to the next, the rise of the boundary layer and wake curves repeats from S1 onward within 4\%, whereas the rise of the passage curve grows from the first to the last stage. The loss therefore does not inherit the growth of the suction side boundary layer.

\begin{figure}
  \centering
  \includegraphics[width=\columnwidth]{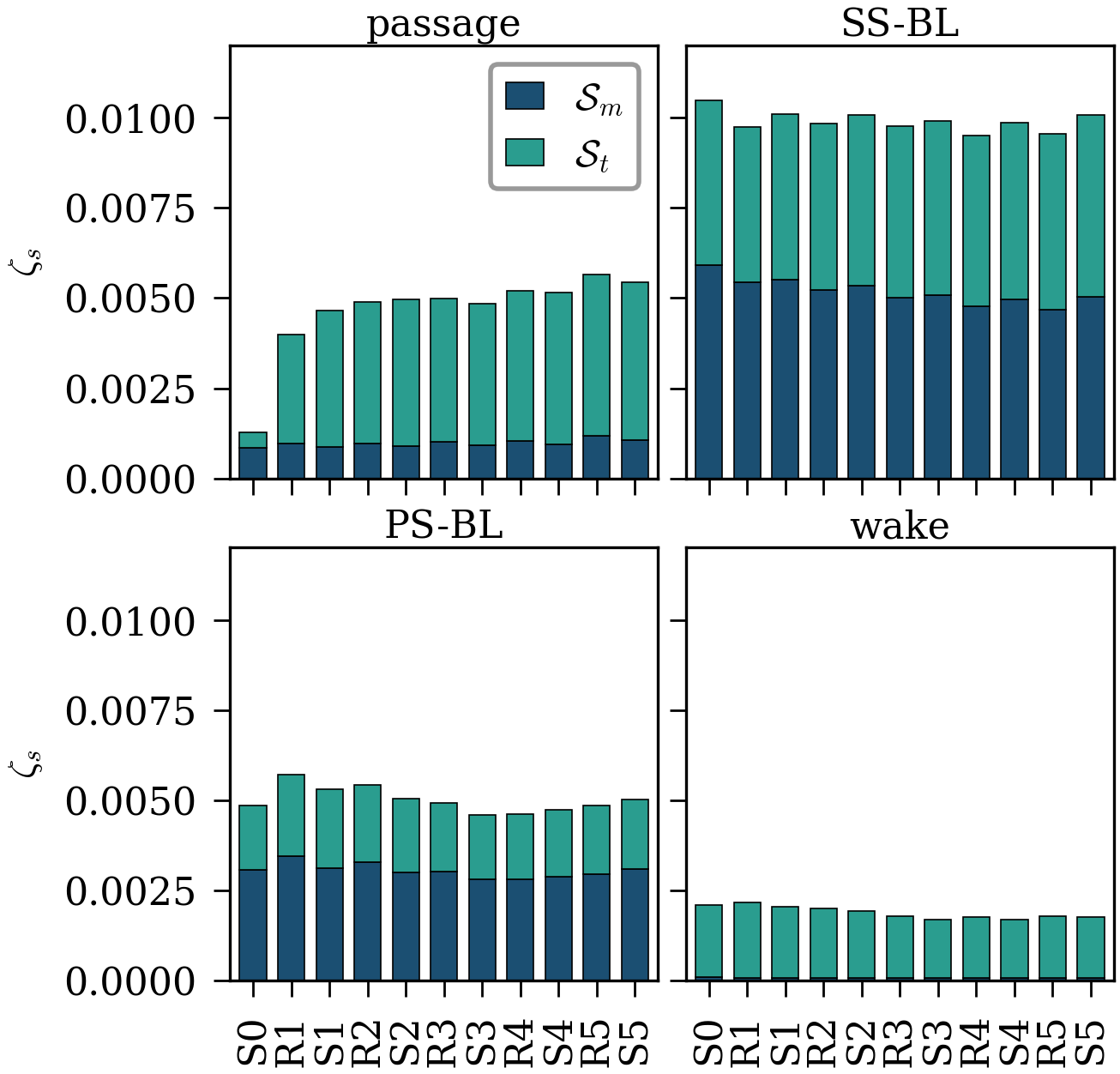}
  \caption{Loss of every row per region, split into the mean strain dissipation $\mathcal{S}_m$ of (\ref{eq:entropyterms}) and the turbulent dissipation $\mathcal{S}_t$ obtained from the turbulent kinetic energy budget, (\ref{eq:epsclosure}).}
  \label{fig:lossterms}
\end{figure}

Figure~\ref{fig:lossterms} splits the loss of every region into its two sources, the dissipation of the mean strain $\mathcal{S}_m$ and the turbulent dissipation $\mathcal{S}_t$ of (\ref{eq:entropyterms}). The suction side boundary layer is the largest contributor in every row, S0 included, with 45 to 48\% of the row loss, which $\mathcal{S}_m$ and $\mathcal{S}_t$ share almost equally in a split that does not change from S2 on. The pressure side boundary layer contributes 21 to 26\% of the row loss, two thirds of it through $\mathcal{S}_m$. The wake contributes 8 to 10\%, almost entirely through $\mathcal{S}_t$, slightly more in the rotors than in the stators and slowly less along the stages. The passage contributes the remaining 18\% in R1 and 26\% in S5. Its $\mathcal{S}_m$, the shearing of the chopped wakes by the mean flow of the row, is the same in every row, whereas its $\mathcal{S}_t$ grows by half between R1 and R5, is still rising in the last stage, and from the second stage on equals the $\mathcal{S}_t$ of the suction side boundary layer. This growing part is the loss of the wakes and of the turbulence received from upstream, which a mixing plane calculation charges to the interface \citep{denton1993}. Here it is generated inside the next row, spread over its whole length, and it has not reached a settled value after five stages, although the last three rows lie within 10\% of each other.

The row loss and its split between mean strain and turbulence respect the loss buckets that \citet{przytarski2026gt2} formed for the same simulation.

\subsection{Turbulent kinetic energy budget}\label{sec:res:tke}
\begin{figure}
  \centering
  \includegraphics[width=\columnwidth]{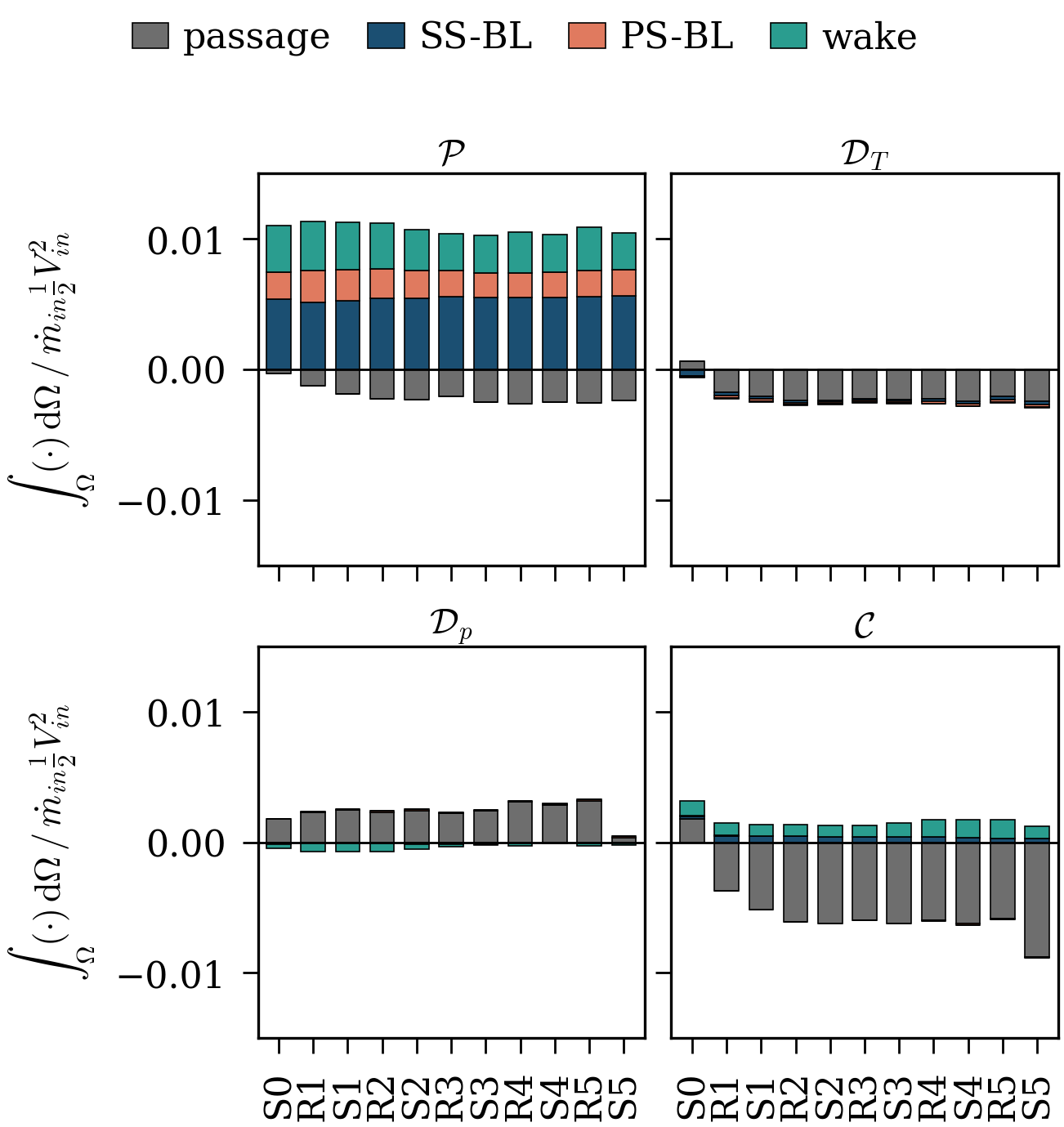}
  \caption{Integral budget of the turbulent kinetic energy of every row, with one panel per term of (\ref{eq:tke}) and the contributions stacked by region, the positive ones above zero and the negative ones below. The dissipation is given by (\ref{eq:epsclosure}) and is shown as $\mathcal{S}_t$ in figure~\ref{fig:lossterms}. The viscous diffusion is below the line width.}
  \label{fig:tkebudget}
\end{figure}

The budget of the turbulent kinetic energy (\ref{eq:tke}) integrated over every region of every row says where the energy that each region dissipates comes from. Figure~\ref{fig:tkebudget} shows it term by term, with the contribution of each region. In the boundary layers and the wake, every term repeats from row to row. The production $\mathcal{P}$ of the suction side boundary layer is the same in every embedded row, 85 to 90\% of it is dissipated inside the suction side boundary layer, and the remaining 10 to 15\% leaves it by advection ($\mathcal{C} > 0$) through the trailing edge into the wake. The pressure side boundary layer produces a third as much and dissipates the same 85 to 90\% of it. The wake dissipates half of its own production and convects the other half out through the outlet station. So far, the budget of every embedded row is that of a single row under the same inflow.

The passage balances differently. Its production is negative from R1 on and settles from R2 at a quarter of the production of the boundary layers and the wake together. The chopped wakes return kinetic energy to the mean flow as the passage strain stretches them, which is the reversible part of wake recovery \citep{smith1966,vanzante2002}. The energy that the passage returns to the mean flow and the energy that it dissipates enter it through two terms. The first is the advection $\mathcal{C}$, which is negative in the passage of every embedded row. Every embedded row receives more fluctuation kinetic energy through its inlet station than it sends out through its outlet station, which is also more than left the row upstream through the same interface. The reason is that the wake of the upstream row is steady in the frame of that row and periodic in the frame of the next, so that its velocity deficit crosses the interface as mean kinetic energy in the upstream frame and as fluctuation energy in the downstream one. The difference is the same at every interface from S1 on. The inlet stator, which has no wake upstream, is the one row with a positive advection, sending out more than it receives. The second term is the pressure transport $\mathcal{D}_p$, the work done by the potential field of the row downstream on the passage of the row upstream. It is positive in the passage of every row from S0 to R5 and comparable to the negative production. In the boundary layers, it is negligible. The last row, S5, has no pressure transport because no row follows it, and its advective inflow is larger by the same amount, so that the dissipation of the passage, and with it the passage loss of figure~\ref{fig:lossterms}, is the same in S5 as in S4. The pressure work of the downstream row therefore passes through the passage without loss. It is the one term of the budget that a row simulated without a neighbour downstream cannot have. A simulation that recycles its outlet to its inlet to mimic a repeating stage \citep{przytarski2021} lacks it too, because the recycling carries the vortical field of the wake and not the potential field of the row that generated it. Its indirect effect on the loss through the boundary layers, which \citet{przytarski2020} found to outweigh the wake recovery at small gaps, is contained in the boundary layer terms, which are the same in every embedded row. The turbulent transport $\mathcal{D}_T$ carries energy out of the passage of every embedded row through the stations and adds almost nothing to the boundary layers or the wake. Summed over the four regions, the transport terms of a row are the net fluxes through its inlet and outlet stations, which do not cancel.

\subsection{Periodic and turbulent content}\label{sec:res:spec}
\begin{figure}
  \centering
  \includegraphics[width=\columnwidth]{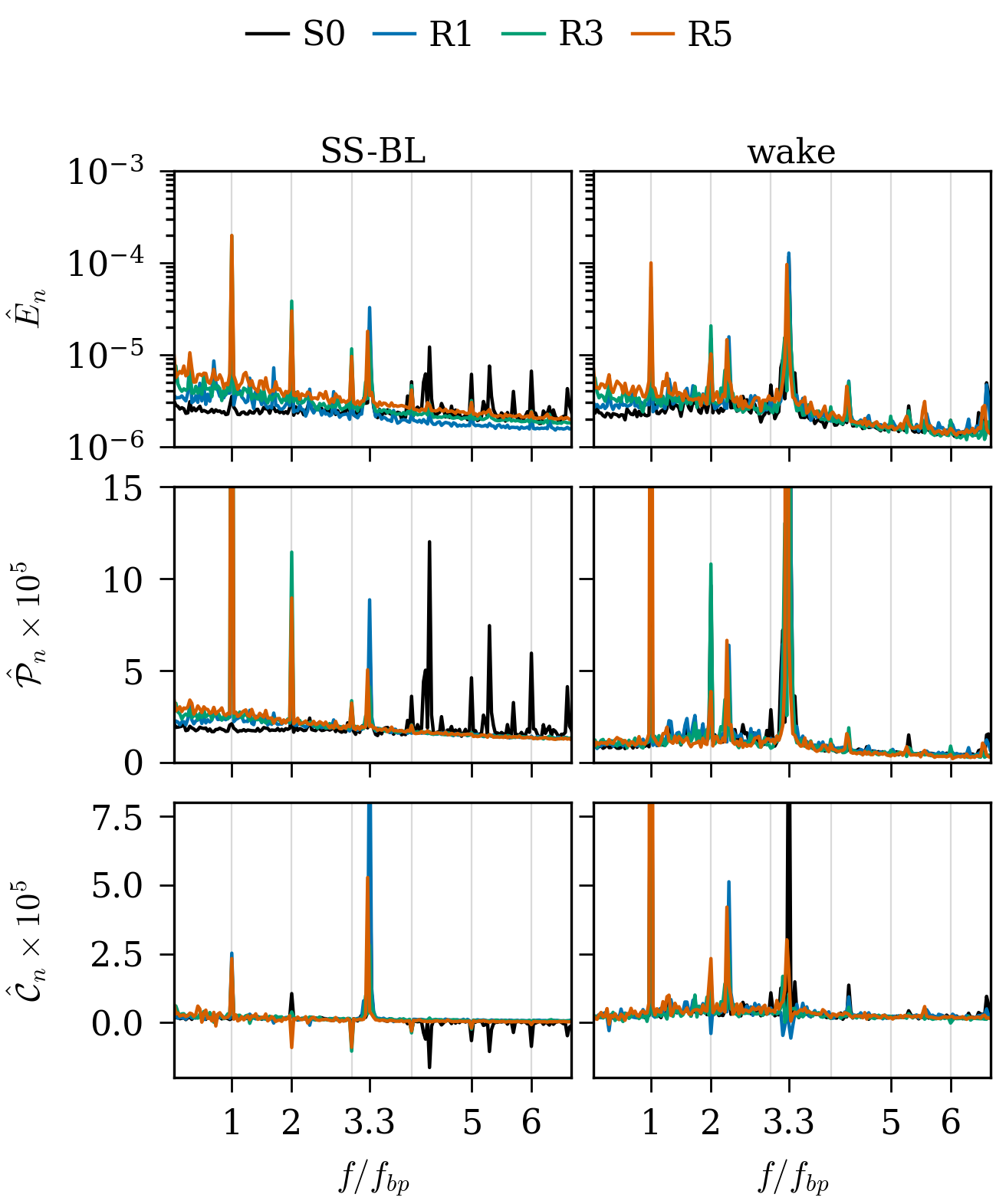}
  \caption{Spectral energy, production and advection of (\ref{eq:modebudget}) against the frequency, for the suction side boundary layer (left) and the wake (right) of S0, R1, R3 and R5, each row over its own inlet reference. The grey lines mark the blade passing harmonics. The production peak at $f/\fbp = 1$ is clipped.}
  \label{fig:modebudget}
\end{figure}

The unsteadiness behind these budgets is described next by the spectral energy $\hat E$ of (\ref{eq:modebudget}), integrated over a region and scaled by the inlet dynamic head of the row. Figure~\ref{fig:modebudget} gives it, with the production and the advection of the same mode below, for the suction side boundary layer and the wake of S0, R1, R3 and R5, the two regions where the periodic content is produced, up to $f/\fbp = 6.7$. The remainder of the spectrum up to the Nyquist frequency $10\,\fbp$ holds only the decaying floor. Above the floor, the energy peaks at two families of frequencies. The first is the blade passing frequency, $f/\fbp = 1$, with its harmonics at 2 and 3, which is the chopped wake of the upstream row. The second sits at $f/\fbp = 3.3$ in every row, or one bin lower, 3.27, from R4 on, with members at 2.3, 4.3, and 0.3. The member at 3.3 is the trailing edge shedding of the row itself. The inlet stator produces it in its wake without any row upstream. Every row sheds at the same ratio because every row has the same trailing edge and the same exit velocity triangle. Its Strouhal number, based on the trailing edge diameter $d_{TE} = 0.023\,\Cax$ and on the exit velocity of the velocity triangle, $V_{exit} = 0.69\,V_{in}$, is $St = 0.28$. The members at $3.3 \pm k$ are the shedding of the upstream row seen from the moving row. A disturbance of frequency $f$ and pitchwise harmonic $m$ in one frame appears in the other at $f - m\fbp$ when the two rows have the same pitch \citep{tyler1962}, so that the shedding of the upstream row enters a row at $f/\fbp = 3.3 - m$, and the inlet stator accordingly has the member at 3.3 alone. Between the peaks, the three embedded rows fall on one broadband floor, which is the same in R1, R3 and R5 to within a factor of two. The inlet stator differs once more, with a ladder of peaks at $f/\fbp = 4$, 5 and 6 in its suction side boundary layer that no embedded row has, the response of its separated boundary layer to the potential field of R1.

These frequencies define the families and bands of table~\ref{tab:bands}, which are used for every band quantity below. The production $\hat{\mathcal{P}}$ and the advection $\hat{\mathcal{C}}$ of figure~\ref{fig:modebudget} tell the two families apart. In the suction side boundary layer, the production has its largest peak at the blade passing frequency and a second peak at $f/\fbp = 3.3$, a third as large. The advection is close to zero at the blade passing frequency in both the suction side boundary layer and the wake, so the blade passing mode is produced and dissipated in the region where it is produced, whereas at $f/\fbp = 3.3$ the advection is positive in both regions, so the shedding mode leaves the suction side boundary layer through the trailing edge and the wake through the outlet station. In the wake, the largest periodic production is at 3.3, 2.3, and 4.3.

\begin{table}
  \caption{Frequency families and bands. $n$ is the bin of (\ref{eq:dft}), with $f/\fbp = n/30$. Each family holds the bins within one of its centres.}
  \label{tab:bands}
  \centering
  \footnotesize
  \setlength{\tabcolsep}{3pt}
  \begin{tabular*}{\columnwidth}{@{\extracolsep{\fill}}llr@{}}
    \hline
    band & centres, $f/\fbp$ & bins \\
    \hline
    blade passing family & $1, 2, 3, \dots$ & 29 \\
    trailing edge shedding family & $3.3, 3.3 \pm 1, 3.3 \pm 2, \dots$ & 30 \\
    low band & $\le 0.5$, outside the families & 12 \\
    broadband & remainder & 229 \\
    \hline
  \end{tabular*}
\end{table}

\begin{figure*}
  \centering
  \includegraphics[width=\textwidth]{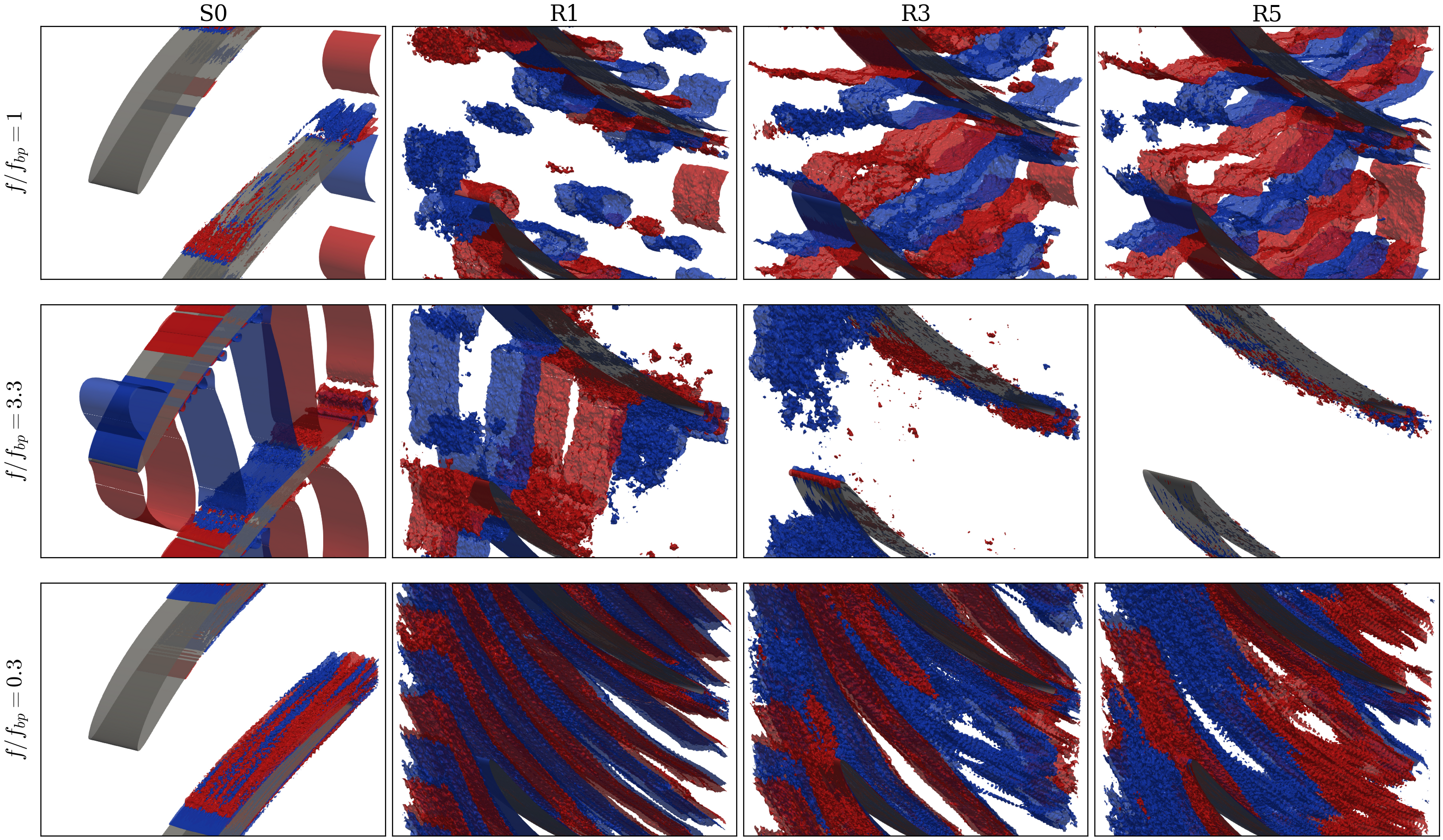}
  \caption{Fourier modes of the streamwise velocity in S0, R1, R3 and R5 at the blade passing frequency ($f/\fbp = 1$), at the trailing edge shedding frequency (3.3) and in the low band (0.3). The isosurfaces are $\Re\,\hat u_s$ at plus and minus a fraction of the 99th percentile of $|\Re\,\hat u_s|$ of R3 at that frequency, one half for the first two lines and two for the last, at the same level in every row. Red is positive, blue negative, and the blade grey. One pitch and the full span are shown, with the flow from left to right.}
  \label{fig:modes3d}
\end{figure*}

\begin{figure}
  \centering
  \includegraphics[width=\columnwidth]{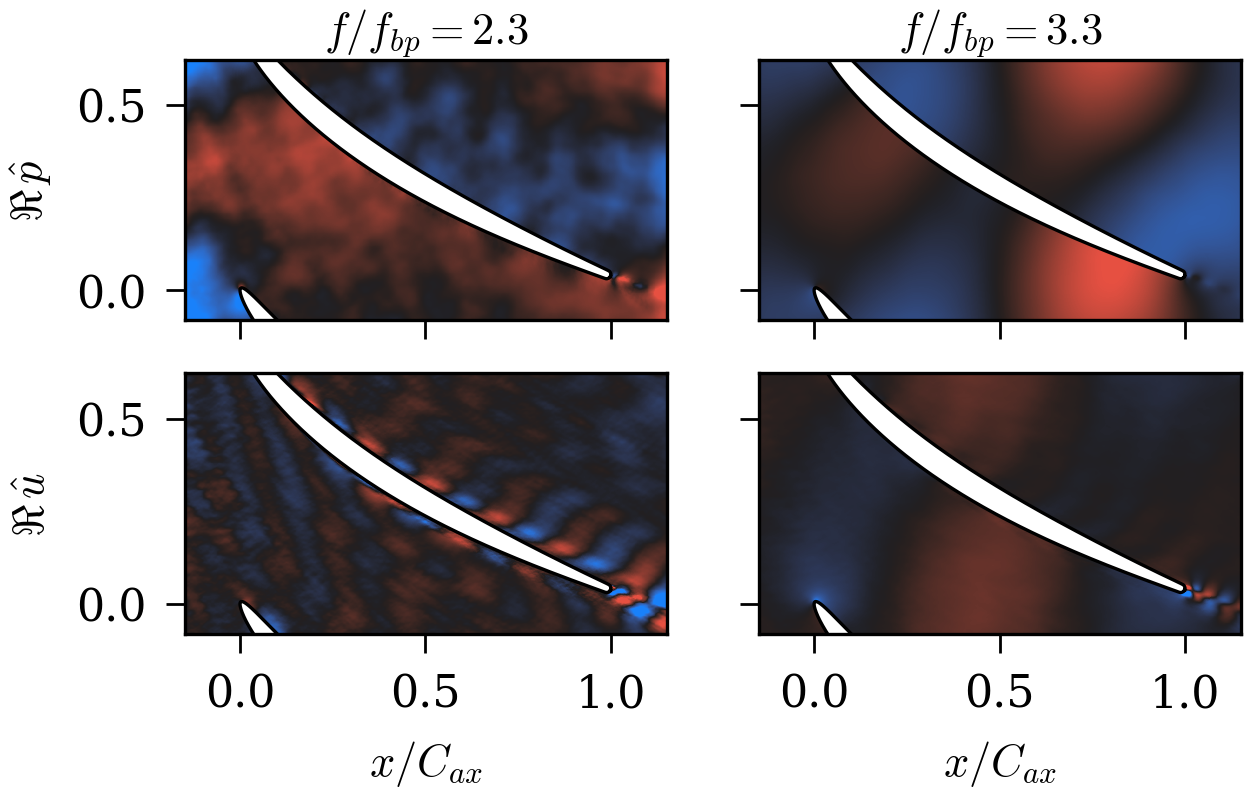}
  \caption{Spanwise mean modes of R1 at $f/\fbp = 2.3$ (left) and 3.3 (right) over one pitch. The top row is the real part of the pressure $\hat p$ and the bottom row that of the velocity $\hat u$, each panel saturated at the 99th percentile of its magnitude.}
  \label{fig:shedwave}
\end{figure}

The shapes of the modes identify the structures behind the families. Figure~\ref{fig:modes3d} shows the three of interest in the four rows. The blade passing mode crosses the passage of the embedded rows as sheets that are uniform in the span and bowed by the velocity difference between the suction and the pressure side, $F_{red}$ of them along the axial chord, which is the chopped wake of the upstream row. The sheets are fully formed in R3 and R5 and still fragmented in R1, where the wake of S0 is the first one to be chopped, while in S0 the same mode fills only the rear of the passage, being the potential field of R1. The mode at 3.3 is two structures at one frequency, which figure~\ref{fig:shedwave} separates on the spanwise mean of R1. At the trailing edge and in the near wake, it is the shedding of the row itself. In the passage, velocity and pressure carry the same smooth lobes, with $|\hat p| \approx 0.8\,\rho c|\hat u|$, the impedance of a plane wave, a wavelength of the order of the acoustic one, $c/(3.3\,\fbp) = 0.6\,\Cax$, and continuity across the sliding interfaces from S0 to S5, so this part is a coherent pressure disturbance at the shedding frequency. It is radiated by the shedding of every blade of the machine, locked in phase by the single periodic passage. The $m = 0$ part of such a disturbance keeps its frequency through the frame change. The member at 2.3, on the left of figure~\ref{fig:shedwave}, is the opposite. Its velocity is a train of bands at the convective wavelength $V_{in}/(2.3\,\fbp) = 0.17\,\Cax$ and its pressure is weak, $|\hat p| \approx 0.1\,\rho c|\hat u|$, which is the shedding of S0 convected through the rotor passage, as the frame change predicts. The mode at $f/\fbp = 0.3$ in figure~\ref{fig:modes3d} is the member $3.3 - 3$ of the same family, which is why it is the most energetic nonharmonic mode of the boundary layers. In the embedded rows, it appears as streaks aligned with the flow and periodic in the span, which fill the passage and wrap the suction side, while in S0 the streaks sit on the separated suction side alone. The record resolves this frequency over nine cycles, so its amplitude carries the largest uncertainty of the three.

\subsection{Budget by frequency band}\label{sec:res:band}
\begin{figure}
  \centering
  \includegraphics[width=\columnwidth]{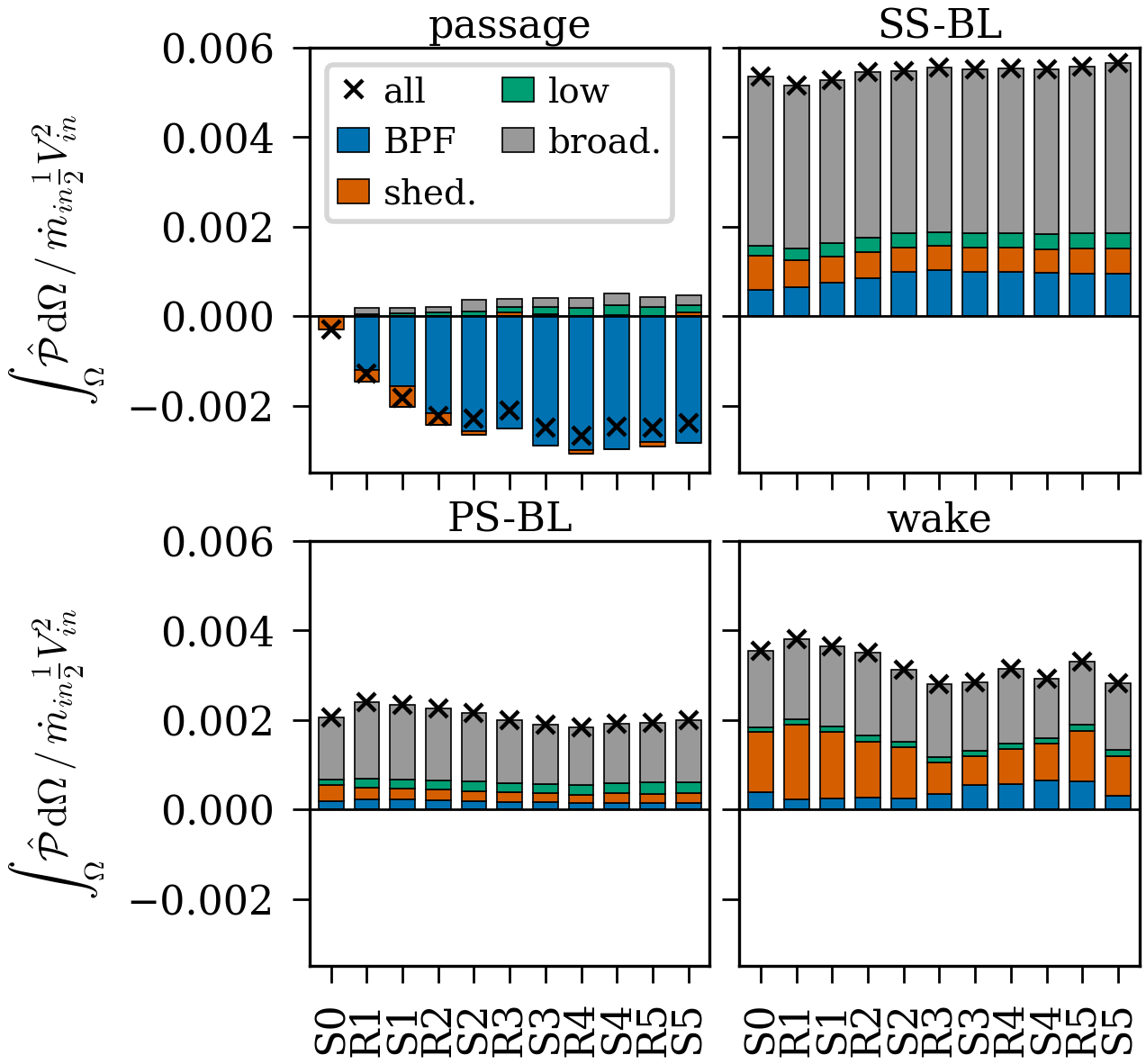}
  \caption{Production $\mathcal{P}$ of every row per region, split into the bands of table~\ref{tab:bands}. The bars stack the positive contributions above zero and the negative ones below. The crosses mark the total production of the region.}
  \label{fig:bandprod}
\end{figure}

Figure~\ref{fig:bandprod} splits the production $\mathcal{P}$ of every region, the term that feeds the turbulent dissipation of figure~\ref{fig:lossterms}, into the bands of table~\ref{tab:bands}. In the suction side boundary layer, the broadband accounts for 75\% of the production and the two periodic families for the other 25\%, 17\% for the blade passing family and 8\% for the trailing edge shedding family, in proportions that do not change from S2 on. The pressure side boundary layer has the same proportions at a third of the production. The wake has the largest periodic share of production of any region, with the trailing edge shedding family at twice the blade passing family, and this periodic share decreases along the stages. The negative production of the passage belongs to the blade passing family alone, the three other bands being an order of magnitude smaller, so it is nothing but the chopped wake of the upstream row returning its kinetic energy to the mean flow.

\begin{figure*}
  \centering
  \includegraphics[width=\textwidth]{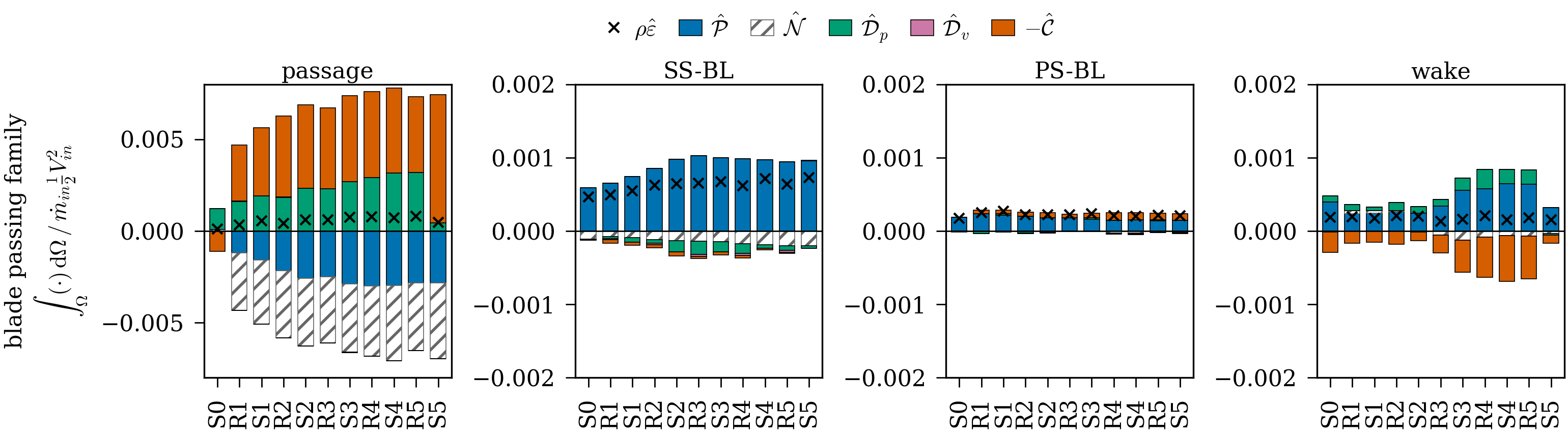}
  \caption{Budget of the blade passing family of every row per region, obtained by summing (\ref{eq:modebudget}) over the family and written in gain form. The bars are the production $\hat{\mathcal{P}}$, the pressure transport $\hat{\mathcal{D}}_p$, the viscous diffusion $\hat{\mathcal{D}}_v$ and the advective gain $-\hat{\mathcal{C}}$, the hatched bars the nonlinear term $\hat{\mathcal{N}}$ and the crosses the dissipation of the family. Note the different scale of the passage.}
  \label{fig:bandbpf}
\end{figure*}

The budget restricted to the blade passing family, that is, (\ref{eq:modebudget}) summed over the bins of the family, follows the chopped wake through the row. Figure~\ref{fig:bandbpf} shows it in gain form, with the terms that add energy to the family above zero and those that remove it below. In the passage, the family enters by the two routes of \S\ref{sec:res:tke}, the advection and the pressure transport, and from R2 on it holds 90 to 100\% of the pressure transport of figure~\ref{fig:tkebudget}. It leaves by the negative production and by the nonlinear term $\hat{\mathcal{N}}$. The dissipation of the family in the passage is a tenth of what enters it, so the deterministic wake is converted in the passage rather than dissipated in it. In the suction side boundary layer, the production and the dissipation of the family balance in every row, so the family is produced by the mean shear acting on the wake-induced strips and dissipated inside the suction side boundary layer. The pressure side boundary layer shows the same balance at a lower production. In the wake, the family is produced at the trailing edge, and from S3 on, the pressure transport of the downstream potential field feeds the family while the advection removes the same amount from it, the same reversible exchange as in the passage. The trailing edge shedding family, which is not shown, is the band of the wake. The wake produces it, most in R1 and least in the aft stators. The pressure transport, the nonlinear term, and the advection carry it out, so that its dissipation in the wake is only a fifth to a quarter of its production. In the boundary layers it is produced and dissipated locally at a level that is constant from R1. In the passage it enters through the inlet station, most in S1 behind the strongest shedding of the machine and at a settled level from R2. The periodic content of the flow is therefore produced in the boundary layers and in the wake, converted in the passage, and dissipated where it is produced.

\subsection{Exchange between the blade passing content and the turbulence}\label{sec:res:triad}
\begin{figure}
  \centering
  \includegraphics[width=\columnwidth]{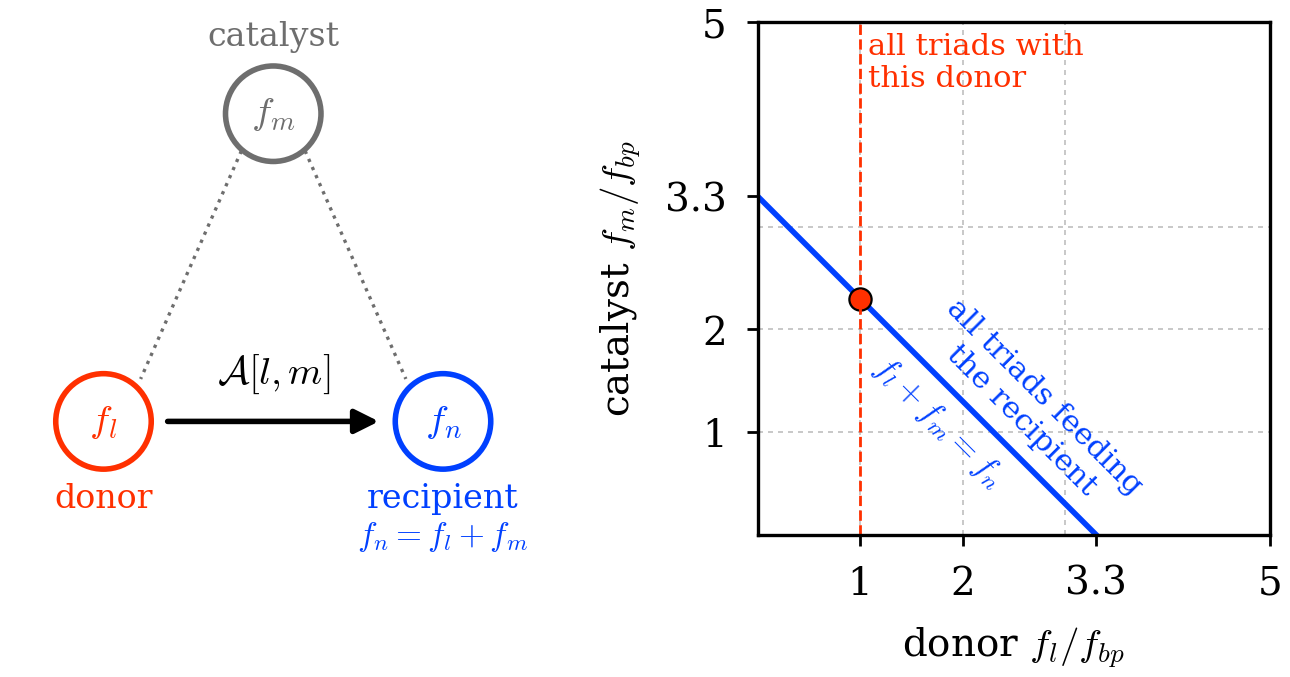}
  \caption{One triad and its place on the exchange map. On the left, the donor $l$ hands the energy $\mathcal{A}[l,m]$ to the recipient $n = l + m$ while the catalyst $m$ enables the exchange and gains nothing from it. On the right, the triad is one point $(f_l, f_m)$ of the map. Every triad that feeds the same recipient lies on the anti-diagonal $f_l + f_m = f_n$, while every triad with the same donor lies on one vertical line. The colours are those of figure~\ref{fig:exmaps}, red where the recipient gains and blue where it loses.}
  \label{fig:triadsketch}
\end{figure}

Summed over the modes, the nonlinear term is the turbulent transport, but mode by mode it moves energy between frequencies. Figure~\ref{fig:bandbpf} shows that the blade passing family loses energy to it in the passage by an amount that repeats from R2. This subsection follows that amount to the exchanges that carry it. The exchange is read from the triads of (\ref{eq:triad}), which figure~\ref{fig:triadsketch} sketches. Within a triad, the donor $l$ hands the energy $\mathcal{A}[l,m]$ of (\ref{eq:anti}) to the recipient $n = l + m$ while the catalyst $m$ enables the exchange without gaining from it, as in the cylinder wakes of \citet{baj2017} and the jets of \citet{nekkanti2025}. On the map of $\mathcal{A}$ against the donor and the catalyst frequencies, each triad is one point. Every triad that feeds the same recipient lies on the anti-diagonal $f_l + f_m = f_n$, while every triad with the same donor lies on one vertical line. The map is red where the recipient gains and blue where it loses. The sum along an anti-diagonal is the net exchange of the recipient, the sum over a vertical line the net donation of the donor, and the sum over the block cut out by two bands of table~\ref{tab:bands} the net transfer from one band to the other. Every quantity below is $\mathcal{A}$ or a sum of it, scaled by the gross exchange of the region, $\tfrac12\sum|\mathcal{A}|$. The maps are shown for R5, the rotor with the most mixed inflow. R1 is compared with R5 where the inflow matters.

\begin{figure*}
  \centering
  \includegraphics[width=\textwidth]{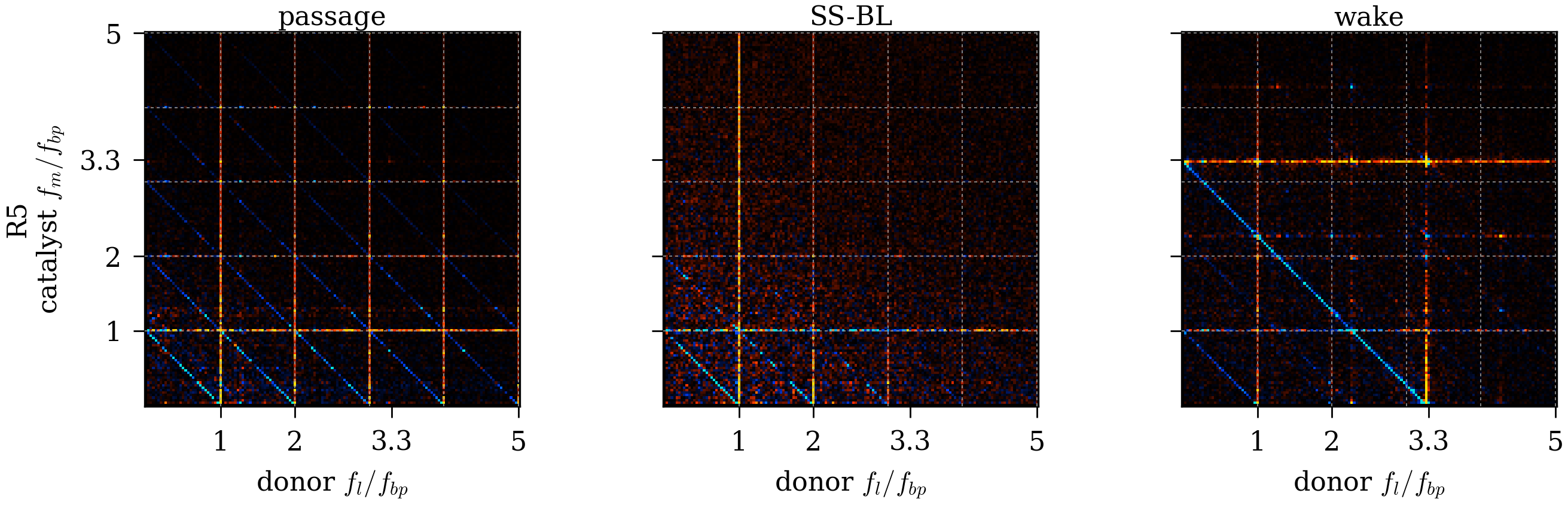}
  \caption{Exchange $\mathcal{A}[l,m]$ of (\ref{eq:anti}) in the passage, the suction side boundary layer and the wake of R5, with the donor $l$ and the catalyst $m$ identified by their frequencies and the recipient at $l + m$. The exchange is positive where the recipient gains. Each panel is saturated at the 99.5th percentile of its entries. The dashed lines mark the blade passing harmonics.}
  \label{fig:exmaps}
\end{figure*}

The maps of R5 (figure~\ref{fig:exmaps}) show one pattern per region. In the passage, the blade passing harmonics appear twice. They appear as red columns at $f_l = k\fbp$, where a harmonic is the donor and gives energy to every recipient $k\fbp + f_m$ above it, and as blue anti-diagonals at $f_l + f_m = k\fbp$, where a harmonic is the recipient and loses, that is, gives energy to the donor $f_l$ below it. The two together mean that each harmonic gives energy to the continuum on both sides of its own frequency. In each of these triads, a mode of the continuum, advected by the mode that completes the triad, takes energy from the coherent sheet of the chopped wake, which thereby loses energy to the whole spectrum at once, the scattering of a coherent structure by the turbulence around it. The red row at $f_m = \fbp$ is a third role of the blade passing mode, that of the catalyst. In these triads it neither gains nor loses but enables the transfer from every continuum mode $f_l$ to the mode $f_l + \fbp$. The members of the shedding family at 2.3 and 4.3 leave fainter red columns of their own. In the suction side boundary layer, the structure is a red column at $f_l = \fbp$, which means that the blade passing mode is the donor of every recipient $\fbp + f_m$, catalysed by the whole continuum, so the wake-induced strip feeds the turbulence of the boundary layer mode by mode. In the wake, a red row and a red column cross at $f/\fbp = 3.3$ and a blue anti-diagonal runs through $f_l + f_m = 3.3\,\fbp$, so the shedding mode acts as a catalyst, as a donor and as the recipient that loses. Across the rows, which are not shown, the anti-diagonals of the passage are absent in S0, where no wake is chopped, complete in R1, from the first chopped wake, and unchanged in R3 and R5. The column of the boundary layer is faint in S0 and in place from R1. The pattern of the wake is the same in every row, S0 included, so it does not depend on the wakes received from upstream.

\begin{figure}
  \centering
  \includegraphics[width=\columnwidth]{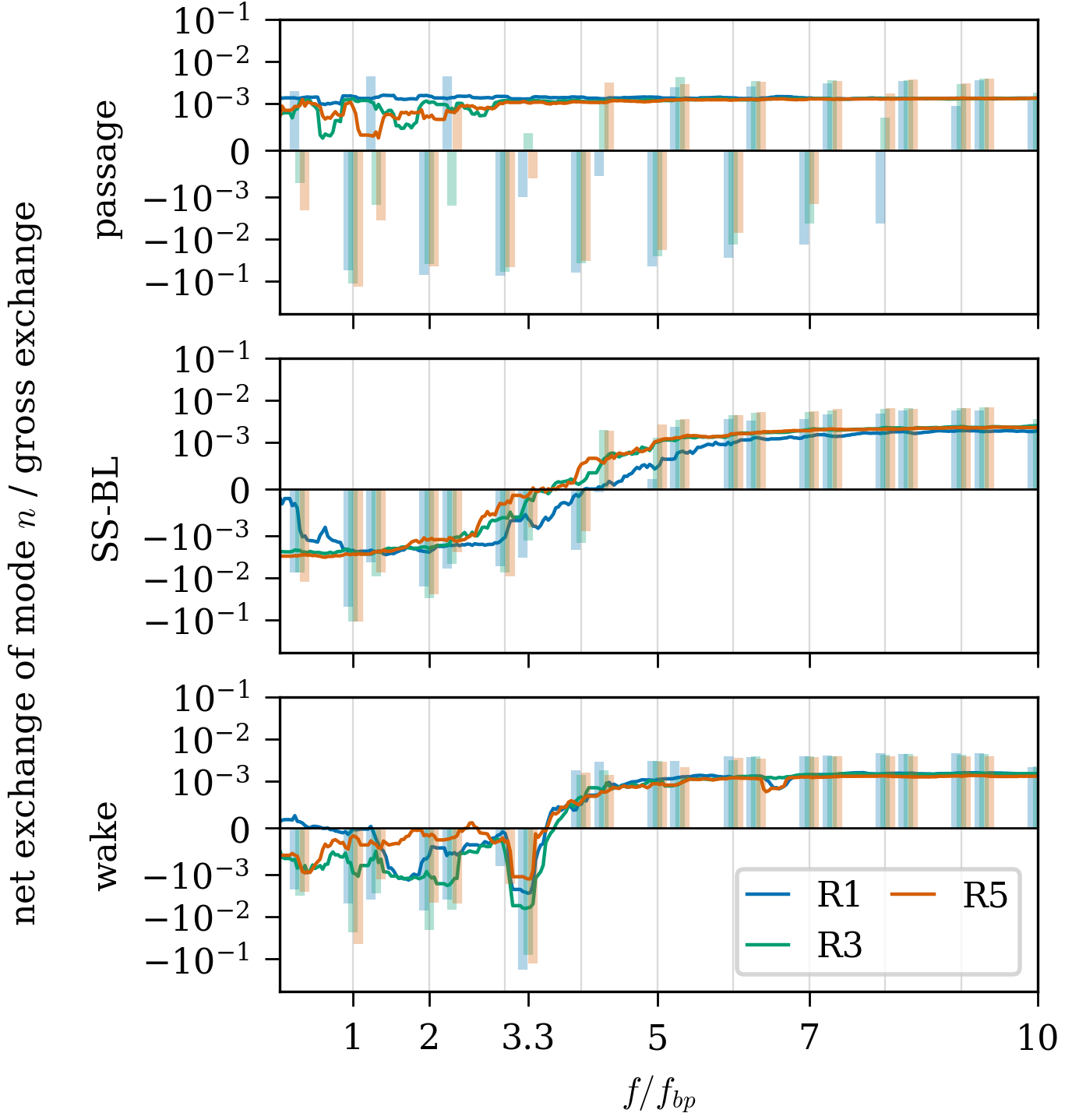}
  \caption{Net exchange of every mode, $\sum_l \mathcal{A}[l, n-l]$, over the gross exchange, for R1, R3 and R5. The blade passing and trailing edge shedding families are drawn as stems and the rest of the spectrum as a line averaged over nine bins. The axis is symmetric logarithmic, linear below $10^{-3}$. The grey lines mark the blade passing harmonics.}
  \label{fig:netex}
\end{figure}

Summed along the anti-diagonals, the map gives the net exchange of every mode (figure~\ref{fig:netex}). The two periodic families are drawn as stems and the rest of the spectrum as a line averaged over nine bins. In the suction side boundary layer and in the wake of the three embedded rows, the continuum changes sign once, at $f/\fbp = 3.3$. Below it, every mode is a net donor, and above it every mode is a net receiver, with the periodic modes standing out on the donor side. The one exception is the member at $f/\fbp = 2.3$, which receives from the mode at 3.3 the difference frequency gain of a modulated wake \citep{baj2017}. The passage has no such divide. Its continuum receives energy at every frequency up to the Nyquist limit, donated by the blade passing frequency and its harmonics alone. The blade passing mode donates 0.13 of the gross exchange of the passage in R5 and its harmonics a further 0.14 together. The energy is concentrated while the exchange is not. Ranked by energy, the first ten modes of a region hold 35\% of the energy in the suction side boundary layer and 60 to 80\% in the passage, yet the triads formed within them carry less than 5\% of the gross exchange. Ninety per cent of the exchange needs more than 200 of the 300 modes in every region and row. The periodic modes donate their energy to a continuum that no compact set of triads describes, so the band is the natural unit of the transfer.

Summed over the blocks of the bands of table~\ref{tab:bands}, numbers that no figure shows, the map gives the transfer between families. In the passage, the transfer from the blade passing family to the broadband is 0.23 of the gross exchange in R1 and in R5 alike, with R3 in between. R1 has, in addition, a transfer from the blade passing family to the trailing edge shedding family and from that family to the broadband, both from the shedding of S0, which reaches R1 unmixed, and both fall to a third of their value by R3. In the suction side boundary layer, the transfer from the blade passing family to the broadband grows from 0.04 in R1 to 0.10 in R5, and the low band starts to feed the broadband from R3. In the wake, the transfer from the trailing edge shedding family to the broadband halves between R1 and R5, as the wake arrives at the row already turbulent, while the blade passing family begins to feed the broadband of the wake from R3. From R3 on, the band sums of a row are those of R5 to within 0.02 of the gross exchange.

%% ------------------------------------------------------------------
\section{Conclusions}\label{sec:conclusions}
The entropy and turbulent kinetic energy budgets of every row of an eleven-row compressor have been evaluated by region and by frequency family from one wall-resolved simulation. Table~\ref{tab:onset} collects, for each quantity, the row from which it is settled to the stated tolerance, which is the information a stage-by-stage model needs. The limits of the study are those of the simulation, namely one operating point, one airfoil, a quasi-three-dimensional span, a single periodic passage that locks the trailing edge shedding of all blades in phase and so sets the amplitude of the pressure disturbance at the shedding frequency, and a record of thirty blade passing periods that resolves the low band over nine cycles. The quantities that the five stages do not settle, the turbulent dissipation of the passage and the production spectrum of the wake, are those that depend on the mixing of the inflow, and a longer machine is needed for them.

\begin{table}
  \caption{Row from which each quantity is settled, with the tolerance.}
  \label{tab:onset}
  \centering
  \footnotesize
  \setlength{\tabcolsep}{3pt}
  \begin{tabular*}{\columnwidth}{@{\extracolsep{\fill}}p{1.45in}cp{0.95in}@{}}
    \hline
    quantity & from & tolerance \\
    \hline
    shape of the loading, embedded rows & R1 & same shape, shifted by the pressure rise \\
    loss, boundary layers and wake & S1 & 4\% \\
    production and dissipation, boundary layers and wake & R1 & 5\% \\
    passage terms of the energy budget & R2 & 5\% \\
    advective exchange at the stations & S1 & 5\% \\
    production spectrum, boundary layers and passage & S3 & 10\% of the production norm \\
    transfer, blade passing to broadband, passage & R1 & 0.02 of the gross exchange \\
    transfer, blade passing to broadband, boundary layers & R3 & 0.02 of the gross exchange \\
    \hline
  \end{tabular*}
\end{table}

The first question was where the loss of an embedded row is generated. Its entropy generation amounts to 0.021 to 0.023 of its inlet dynamic head. The boundary layers and the wake generate three-quarters of it, the same in every embedded row from the first stator, and half of it by the mean strain. This part does not depend on the thickness of the suction side boundary layer, which grows with the earlier transition of the aft rows. The passage generates the remaining quarter, which is the one part that grows along the stages. It is the turbulent dissipation of the wakes and of the turbulence received from upstream, the loss that a mixing plane calculation charges to the interface, generated here inside the next row over its whole length.

The second question was how the energy budget of each region is balanced. The boundary layers and the wake of an embedded row balance as those of a single row under the same inflow. The passage produces no turbulence. It receives the chopped wake as fluctuation energy of the row frame, returns a quarter of the production of the boundary layers and the wake to the mean flow through a negative production, and dissipates the rest. The potential field of the row downstream does work on the passage of every row that has one. The advection carries the same amount out of the passage, so the passage does not dissipate the pressure work. A row simulated without a downstream neighbour cannot have this exchange, whether its inflow is clean, comes from bars, or is recycled from its own outlet, whereas a row with one upstream and one downstream neighbour reproduces the integral budget of an embedded row from the second rotor on.

The third question was how the blade passing content hands its energy to the turbulence. In the boundary layers and the wake, every mode below the trailing edge shedding frequency is a net donor and every mode above it a net receiver. In the passage, the blade passing harmonics donate energy to the whole continuum. A few periodic modes hold the energy while the exchange is spread over hundreds of modes, so the band is the unit in which the transfer can be stated. The net transfer from the blade passing family to the broadband of the passage is 0.23 of the gross exchange from the first chopped wake on. The transfer of the boundary layers reaches its value in the third rotor. The deterministic stress of an average passage model and the exchange term that its transport equation requires are, in this flow, the blade passing content of the passage and this transfer. The budgets of this paper give both, together with the row from which each is settled, for the row that the design methods assume and could not so far observe.

%% ------------------------------------------------------------------

\section*{CRediT authorship contribution statement}
\textbf{Gustavo Lopes:} Methodology, Software, Formal analysis, Visualization, Writing -- original draft. \textbf{Matteo Dellacasagrande:} Conceptualization, Investigation (simulation), Data curation, Writing -- review \& editing. \textbf{Pawel J. Przytarski:} Conceptualization, Investigation (simulation), Data curation, Writing -- review \& editing. \textbf{Davide Lengani:} Conceptualization, Supervision, Funding acquisition, Writing -- review \& editing.

\section*{Declaration of competing interest}
The authors declare that they have no known competing financial interests or personal relationships that could have appeared to influence the work reported in this paper.

\section*{Acknowledgements}
This project has received funding from the European Union's Horizon Europe research and innovation programme under the Marie Sklodowska-Curie grant agreement no. 101205669. We acknowledge ISCRA for awarding this project access to the LEONARDO supercomputer, owned by the EuroHPC Joint Undertaking and hosted by CINECA (Italy).

\section*{Data availability}
The data that support the findings of this study are available from the corresponding author upon reasonable request. The parallel framework used for the triadic transfer \citep{lopes2026gpu} is openly available.

\bibliographystyle{cas-model2-names}
\bibliography{refs}

\begin{thebibliography}{32}
\expandafter\ifx\csname natexlab\endcsname\relax\def\natexlab#1{#1}\fi
\providecommand{\url}[1]{\texttt{#1}}
\providecommand{\href}[2]{#2}
\providecommand{\path}[1]{#1}
\providecommand{\DOIprefix}{doi:}
\providecommand{\ArXivprefix}{arXiv:}
\providecommand{\URLprefix}{URL: }
\providecommand{\Pubmedprefix}{pmid:}
\providecommand{\doi}[1]{\href{http://dx.doi.org/#1}{\path{#1}}}
\providecommand{\Pubmed}[1]{\href{pmid:#1}{\path{#1}}}
\providecommand{\bibinfo}[2]{#2}
\ifx\xfnm\relax \def\xfnm[#1]{\unskip,\space#1}\fi
%Type = Article
\bibitem[{Adamczyk et~al.(1986)Adamczyk, Mulac and Celestina}]{adamczyk1986}
\bibinfo{author}{Adamczyk, J.J.}, \bibinfo{author}{Mulac, R.A.},
  \bibinfo{author}{Celestina, M.L.}, \bibinfo{year}{1986}.
\newblock \bibinfo{title}{A model for closing the inviscid form of the
  average-passage equation system}.
\newblock \bibinfo{journal}{Journal of Turbomachinery} \bibinfo{volume}{108},
  \bibinfo{pages}{180--186}.
%Type = Article
\bibitem[{Baj and Buxton(2017)}]{baj2017}
\bibinfo{author}{Baj, P.}, \bibinfo{author}{Buxton, O.R.H.},
  \bibinfo{year}{2017}.
\newblock \bibinfo{title}{Interscale energy transfer in the merger of wakes of
  a multiscale array of rectangular cylinders}.
\newblock \bibinfo{journal}{Physical Review Fluids} \bibinfo{volume}{2},
  \bibinfo{pages}{114607}.
%Type = Article
\bibitem[{Biswas et~al.(2022)Biswas, Cicolin and Buxton}]{biswas2022}
\bibinfo{author}{Biswas, N.}, \bibinfo{author}{Cicolin, M.M.},
  \bibinfo{author}{Buxton, O.R.H.}, \bibinfo{year}{2022}.
\newblock \bibinfo{title}{Energy exchanges in the flow past a cylinder with a
  leeward control rod}.
\newblock \bibinfo{journal}{Journal of Fluid Mechanics} \bibinfo{volume}{941},
  \bibinfo{pages}{A36}.
%Type = Article
\bibitem[{Camp and Shin(1995)}]{camp1995}
\bibinfo{author}{Camp, T.R.}, \bibinfo{author}{Shin, H.W.},
  \bibinfo{year}{1995}.
\newblock \bibinfo{title}{Turbulence intensity and length scale measurements in
  multistage compressors}.
\newblock \bibinfo{journal}{Journal of Turbomachinery} \bibinfo{volume}{117},
  \bibinfo{pages}{38--46}.
%Type = Article
\bibitem[{Cheung and Zaki(2014)}]{cheung2014}
\bibinfo{author}{Cheung, L.C.}, \bibinfo{author}{Zaki, T.A.},
  \bibinfo{year}{2014}.
\newblock \bibinfo{title}{An exact representation of the nonlinear triad
  interaction terms in spectral space}.
\newblock \bibinfo{journal}{Journal of Fluid Mechanics} \bibinfo{volume}{748},
  \bibinfo{pages}{175--188}.
%Type = Article
\bibitem[{Coleman et~al.(2018)Coleman, Rumsey and Spalart}]{coleman2018}
\bibinfo{author}{Coleman, G.N.}, \bibinfo{author}{Rumsey, C.L.},
  \bibinfo{author}{Spalart, P.R.}, \bibinfo{year}{2018}.
\newblock \bibinfo{title}{Numerical study of turbulent separation bubbles with
  varying pressure gradient and {R}eynolds number}.
\newblock \bibinfo{journal}{Journal of Fluid Mechanics} \bibinfo{volume}{847},
  \bibinfo{pages}{28--70}.
%Type = Article
\bibitem[{Cumpsty and Horlock(2006)}]{cumpsty2006}
\bibinfo{author}{Cumpsty, N.A.}, \bibinfo{author}{Horlock, J.H.},
  \bibinfo{year}{2006}.
\newblock \bibinfo{title}{Averaging nonuniform flow for a purpose}.
\newblock \bibinfo{journal}{Journal of Turbomachinery} \bibinfo{volume}{128},
  \bibinfo{pages}{120--129}.
%Type = Article
\bibitem[{Denton(1993)}]{denton1993}
\bibinfo{author}{Denton, J.D.}, \bibinfo{year}{1993}.
\newblock \bibinfo{title}{The 1993 {IGTI} scholar lecture: Loss mechanisms in
  turbomachines}.
\newblock \bibinfo{journal}{Journal of Turbomachinery} \bibinfo{volume}{115},
  \bibinfo{pages}{621--656}.
%Type = Article
\bibitem[{Gourdain(2015)}]{gourdain2015}
\bibinfo{author}{Gourdain, N.}, \bibinfo{year}{2015}.
\newblock \bibinfo{title}{Prediction of the unsteady turbulent flow in an axial
  compressor stage. part 1: Comparison of unsteady {RANS} and {LES} with
  experiments}.
\newblock \bibinfo{journal}{Computers \& Fluids} \bibinfo{volume}{106},
  \bibinfo{pages}{119--129}.
%Type = Article
\bibitem[{Halstead et~al.(1997)Halstead, Wisler, Okiishi, Walker, Hodson and
  Shin}]{halstead1997a}
\bibinfo{author}{Halstead, D.E.}, \bibinfo{author}{Wisler, D.C.},
  \bibinfo{author}{Okiishi, T.H.}, \bibinfo{author}{Walker, G.J.},
  \bibinfo{author}{Hodson, H.P.}, \bibinfo{author}{Shin, H.W.},
  \bibinfo{year}{1997}.
\newblock \bibinfo{title}{Boundary layer development in axial compressors and
  turbines: Part 1 of 4---composite picture}.
\newblock \bibinfo{journal}{Journal of Turbomachinery} \bibinfo{volume}{119},
  \bibinfo{pages}{114--127}.
%Type = Article
\bibitem[{Lopes et~al.(2026a)Lopes, Rosenzweig, Przytarski, Sandberg and
  Lengani}]{lopes2026gpu}
\bibinfo{author}{Lopes, G.}, \bibinfo{author}{Rosenzweig, M.},
  \bibinfo{author}{Przytarski, P.J.}, \bibinfo{author}{Sandberg, R.D.},
  \bibinfo{author}{Lengani, D.}, \bibinfo{year}{2026}a.
\newblock \bibinfo{title}{A {GPU} framework for computing multiscale triadic
  interactions in turbulent flows}.
\newblock \bibinfo{journal}{Computers \& Fluids} \bibinfo{volume}{321},
  \bibinfo{pages}{107298}.
%Type = Article
\bibitem[{Lopes et~al.(2026b)Lopes, Tene~Hedje, Bricteux, Lavagnoli,
  Dellacasagrande, Przytarski and Lengani}]{lopes2026jt}
\bibinfo{author}{Lopes, G.}, \bibinfo{author}{Tene~Hedje, P.},
  \bibinfo{author}{Bricteux, L.}, \bibinfo{author}{Lavagnoli, S.},
  \bibinfo{author}{Dellacasagrande, M.}, \bibinfo{author}{Przytarski, P.},
  \bibinfo{author}{Lengani, D.}, \bibinfo{year}{2026}b.
\newblock \bibinfo{title}{Breakdown of the entropy transport terms in a
  high-speed low-pressure turbine}.
\newblock \bibinfo{journal}{Journal of Turbomachinery} \bibinfo{volume}{148},
  \bibinfo{pages}{101004}.
%Type = Article
\bibitem[{Mailach and Vogeler(2002)}]{mailach2002}
\bibinfo{author}{Mailach, R.}, \bibinfo{author}{Vogeler, K.},
  \bibinfo{year}{2002}.
\newblock \bibinfo{title}{Wake-induced boundary layer transition in a low-speed
  axial compressor}.
\newblock \bibinfo{journal}{Flow, Turbulence and Combustion}
  \bibinfo{volume}{69}, \bibinfo{pages}{271--294}.
%Type = Article
\bibitem[{Mayle(1991)}]{mayle1991}
\bibinfo{author}{Mayle, R.E.}, \bibinfo{year}{1991}.
\newblock \bibinfo{title}{The 1991 {IGTI} scholar lecture: The role of
  laminar-turbulent transition in gas turbine engines}.
\newblock \bibinfo{journal}{Journal of Turbomachinery} \bibinfo{volume}{113},
  \bibinfo{pages}{509--537}.
%Type = Article
\bibitem[{Nekkanti et~al.(2025)Nekkanti, Pickering, Schmidt and
  Colonius}]{nekkanti2025}
\bibinfo{author}{Nekkanti, A.}, \bibinfo{author}{Pickering, E.},
  \bibinfo{author}{Schmidt, O.T.}, \bibinfo{author}{Colonius, T.},
  \bibinfo{year}{2025}.
\newblock \bibinfo{title}{Bispectral decomposition and energy transfer in a
  turbulent jet}.
\newblock \bibinfo{journal}{Journal of Fluid Mechanics} \bibinfo{volume}{1025},
  \bibinfo{pages}{A35}.
%Type = Inproceedings
\bibitem[{Przytarski et~al.(2026)Przytarski, Dellacasagrande, Agrawal, Wang and
  Bose}]{przytarski2026gt2}
\bibinfo{author}{Przytarski, P.J.}, \bibinfo{author}{Dellacasagrande, M.},
  \bibinfo{author}{Agrawal, R.}, \bibinfo{author}{Wang, K.},
  \bibinfo{author}{Bose, S.T.}, \bibinfo{year}{2026}.
\newblock \bibinfo{title}{Characterization of a multi-stage compressor flow
  field via scale-resolving simulations}, in: \bibinfo{booktitle}{Proceedings
  of ASME Turbo Expo 2026}, \bibinfo{address}{Milan, Italy}.
\newblock \bibinfo{note}{GT2026-178630}.
%Type = Article
\bibitem[{Przytarski et~al.(2025)Przytarski, Lengani and
  Sandberg}]{przytarski2025}
\bibinfo{author}{Przytarski, P.J.}, \bibinfo{author}{Lengani, D.},
  \bibinfo{author}{Sandberg, R.D.}, \bibinfo{year}{2025}.
\newblock \bibinfo{title}{The impact of inflow unsteadiness on loss
  prediction}.
\newblock \bibinfo{journal}{Journal of Turbomachinery} \bibinfo{volume}{147},
  \bibinfo{pages}{041014}.
%Type = Article
\bibitem[{Przytarski et~al.(2024)Przytarski, Lengani, Simoni and
  Wheeler}]{przytarski2024}
\bibinfo{author}{Przytarski, P.J.}, \bibinfo{author}{Lengani, D.},
  \bibinfo{author}{Simoni, D.}, \bibinfo{author}{Wheeler, A.P.S.},
  \bibinfo{year}{2024}.
\newblock \bibinfo{title}{The role of turbulence transport in mechanical energy
  budgets}.
\newblock \bibinfo{journal}{Journal of Turbomachinery} \bibinfo{volume}{146},
  \bibinfo{pages}{101008}.
%Type = Article
\bibitem[{Przytarski and Wheeler(2020)}]{przytarski2020}
\bibinfo{author}{Przytarski, P.J.}, \bibinfo{author}{Wheeler, A.P.S.},
  \bibinfo{year}{2020}.
\newblock \bibinfo{title}{The effect of gapping on compressor performance}.
\newblock \bibinfo{journal}{Journal of Turbomachinery} \bibinfo{volume}{142},
  \bibinfo{pages}{121006}.
%Type = Article
\bibitem[{Przytarski and Wheeler(2021)}]{przytarski2021}
\bibinfo{author}{Przytarski, P.J.}, \bibinfo{author}{Wheeler, A.P.S.},
  \bibinfo{year}{2021}.
\newblock \bibinfo{title}{Accurate prediction of loss using high fidelity
  methods}.
\newblock \bibinfo{journal}{Journal of Turbomachinery} \bibinfo{volume}{143},
  \bibinfo{pages}{031008}.
%Type = Article
\bibitem[{Sandberg and Michelassi(2019)}]{sandberg2019}
\bibinfo{author}{Sandberg, R.D.}, \bibinfo{author}{Michelassi, V.},
  \bibinfo{year}{2019}.
\newblock \bibinfo{title}{The current state of high-fidelity simulations for
  main gas path turbomachinery components and their industrial impact}.
\newblock \bibinfo{journal}{Flow, Turbulence and Combustion}
  \bibinfo{volume}{102}, \bibinfo{pages}{797--848}.
%Type = Article
\bibitem[{Smith(1966)}]{smith1966}
\bibinfo{author}{Smith, L.H.}, \bibinfo{year}{1966}.
\newblock \bibinfo{title}{Wake dispersion in turbomachines}.
\newblock \bibinfo{journal}{Journal of Basic Engineering} \bibinfo{volume}{88},
  \bibinfo{pages}{688--690}.
%Type = Incollection
\bibitem[{Smith(1970)}]{smith1970}
\bibinfo{author}{Smith, L.H.}, \bibinfo{year}{1970}.
\newblock \bibinfo{title}{Casing boundary layers in multistage axial-flow
  compressors}, in: \bibinfo{editor}{Dzung, L.S.} (Ed.),
  \bibinfo{booktitle}{Flow Research on Blading}. \bibinfo{publisher}{Elsevier},
  \bibinfo{address}{Amsterdam}, pp. \bibinfo{pages}{275--304}.
%Type = Article
\bibitem[{Tyler and Sofrin(1962)}]{tyler1962}
\bibinfo{author}{Tyler, J.M.}, \bibinfo{author}{Sofrin, T.G.},
  \bibinfo{year}{1962}.
\newblock \bibinfo{title}{Axial flow compressor noise studies}.
\newblock \bibinfo{journal}{SAE Transactions} \bibinfo{volume}{70},
  \bibinfo{pages}{309--332}.
%Type = Article
\bibitem[{Van~Zante et~al.(2002)Van~Zante, Adamczyk, Strazisar and
  Okiishi}]{vanzante2002}
\bibinfo{author}{Van~Zante, D.E.}, \bibinfo{author}{Adamczyk, J.J.},
  \bibinfo{author}{Strazisar, A.J.}, \bibinfo{author}{Okiishi, T.H.},
  \bibinfo{year}{2002}.
\newblock \bibinfo{title}{Wake recovery performance benefit in a high-speed
  axial compressor}.
\newblock \bibinfo{journal}{Journal of Turbomachinery} \bibinfo{volume}{124},
  \bibinfo{pages}{275--284}.
%Type = Article
\bibitem[{Waleffe(1992)}]{waleffe1992}
\bibinfo{author}{Waleffe, F.}, \bibinfo{year}{1992}.
\newblock \bibinfo{title}{The nature of triad interactions in homogeneous
  turbulence}.
\newblock \bibinfo{journal}{Physics of Fluids A} \bibinfo{volume}{4},
  \bibinfo{pages}{350--363}.
%Type = Article
\bibitem[{van~de Wall et~al.(2000)van~de Wall, Kadambi and
  Adamczyk}]{vandewall2000}
\bibinfo{author}{van~de Wall, A.G.}, \bibinfo{author}{Kadambi, J.R.},
  \bibinfo{author}{Adamczyk, J.J.}, \bibinfo{year}{2000}.
\newblock \bibinfo{title}{A transport model for the deterministic stresses
  associated with turbomachinery blade row interactions}.
\newblock \bibinfo{journal}{Journal of Turbomachinery} \bibinfo{volume}{122},
  \bibinfo{pages}{593--603}.
%Type = Article
\bibitem[{Wheeler et~al.(2016)Wheeler, Sandberg, Sandham, Pichler, Michelassi
  and Laskowski}]{wheeler2016}
\bibinfo{author}{Wheeler, A.P.S.}, \bibinfo{author}{Sandberg, R.D.},
  \bibinfo{author}{Sandham, N.D.}, \bibinfo{author}{Pichler, R.},
  \bibinfo{author}{Michelassi, V.}, \bibinfo{author}{Laskowski, G.},
  \bibinfo{year}{2016}.
\newblock \bibinfo{title}{Direct numerical simulations of a high-pressure
  turbine vane}.
\newblock \bibinfo{journal}{Journal of Turbomachinery} \bibinfo{volume}{138},
  \bibinfo{pages}{071003}.
%Type = Article
\bibitem[{Wu et~al.(1999)Wu, Jacobs, Hunt and Durbin}]{wu1999}
\bibinfo{author}{Wu, X.}, \bibinfo{author}{Jacobs, R.G.},
  \bibinfo{author}{Hunt, J.C.R.}, \bibinfo{author}{Durbin, P.A.},
  \bibinfo{year}{1999}.
\newblock \bibinfo{title}{Simulation of boundary layer transition induced by
  periodically passing wakes}.
\newblock \bibinfo{journal}{Journal of Fluid Mechanics} \bibinfo{volume}{398},
  \bibinfo{pages}{109--153}.
%Type = Article
\bibitem[{Yeung et~al.(2026)Yeung, Chu and Schmidt}]{yeung2026}
\bibinfo{author}{Yeung, B.}, \bibinfo{author}{Chu, T.},
  \bibinfo{author}{Schmidt, O.T.}, \bibinfo{year}{2026}.
\newblock \bibinfo{title}{Triadic orthogonal decomposition reveals nonlinearity
  in fluid flows}.
\newblock \bibinfo{journal}{Journal of Fluid Mechanics} \bibinfo{volume}{1031},
  \bibinfo{pages}{A34}.
%Type = Article
\bibitem[{Zaki(2013)}]{zaki2013}
\bibinfo{author}{Zaki, T.A.}, \bibinfo{year}{2013}.
\newblock \bibinfo{title}{From streaks to spots and on to turbulence: Exploring
  the dynamics of boundary layer transition}.
\newblock \bibinfo{journal}{Flow, Turbulence and Combustion}
  \bibinfo{volume}{91}, \bibinfo{pages}{451--473}.
%Type = Article
\bibitem[{Zaki et~al.(2010)Zaki, Wissink, Rodi and Durbin}]{zaki2010}
\bibinfo{author}{Zaki, T.A.}, \bibinfo{author}{Wissink, J.G.},
  \bibinfo{author}{Rodi, W.}, \bibinfo{author}{Durbin, P.A.},
  \bibinfo{year}{2010}.
\newblock \bibinfo{title}{Direct numerical simulations of transition in a
  compressor cascade: the influence of free-stream turbulence}.
\newblock \bibinfo{journal}{Journal of Fluid Mechanics} \bibinfo{volume}{665},
  \bibinfo{pages}{57--98}.

\end{thebibliography}

\end{document}